\documentclass[longauth]{aa}  
\usepackage{natbib}
\usepackage{graphicx}
\usepackage{txfonts}
\usepackage{tikz}     

\newcommand{\teff}[0]{\ensuremath{T_\mathrm{eff}}}    
\newcommand{\logg}{\ensuremath{\log g}}
\newcommand{\Gaia}{{\em Gaia}}
\def\phx{{\tt PHOENIX}\xspace}

\usepackage[hyperfootnotes=false]{hyperref}
\definecolor{lime}{HTML}{A6CE39}
\DeclareRobustCommand{\orcidicon}{
	\begin{tikzpicture}
	\draw[lime, fill=lime] (0,0)
	circle [radius=0.16]
	node[white] {{\fontfamily{qag}\selectfont \tiny ID}};
	\draw[white, fill=white] (-0.0625,0.095)
	circle [radius=0.007];
	\end{tikzpicture}
	\hspace{-2mm}
}
\DeclareRobustCommand{\orcit}[1]{
	\href{https://orcid.org/#1}{\orcidicon}
}

\begin{document} 

   \title{Synthetic stellar libraries and simulations for astrophysical parametrization in the \Gaia\ space mission}

   \author{A.J.\ Korn\orcit{0000-0002-3881-6756}  \inst{1}\fnmsep\thanks{Corresponding author, \email{andreas.korn@physics.uu.se}},
          R.~Sordo\inst{2},
          R.~Andrae\inst{3}, R.~Blomme\inst{4}, I.~Brott\inst{5}, J.-C.~Bouret\inst{6}, A.~Chiavassa\inst{7}, P.~de Laverny\inst{7}, 
          R.~Drimmel\inst{8},
          B.~Edvardsson\inst{1}, 
          M.~Fouesneau\inst{3},
          Y.~Fr\'emat\inst{4}, W.-R. Hamann\inst{9}, P.~Hauschildt\inst{5}, D.~Homeier\inst{10}, 
          E. Josselin\inst{11},
          O.~Kochukhov\inst{1}, A.~Lanzafame\inst{12}, A.~Lobel\inst{4}, 
        P.A.~Palicio\inst{7,18,19}, B.~Plez\inst{11}, L.~Sarro\inst{13},  
        F.~Th\'{e}venin\inst{7}\orcit{0000-0002-5032-2476}, A.~Vallenari\inst{2}, J.~Zorec\inst{14},  
        C.A.L.~Bailer-Jones\inst{3}, O.~Creevey\inst{7}, F.~De~Angeli\inst{15}, P.~Montegriffo\inst{16}, G.~Seabroke\inst{17}, M.~Smith\inst{17}
          }

   \institute{Division of Astronomy and Space Physics, Department of Physics and Astronomy, Uppsala University, Box 524, 751 20 Uppsala, Sweden
         \and
             INAF - Osservatorio astronomico di Padova, Vicolo Osservatorio 5,
35122 Padova, Italy
             \and
             Max Planck Institute for Astronomy, Königstuhl 17, 69117 Heidelberg, Germany
             \and
             Royal Observatory of Belgium, Ringlaan 3, 1180 Brussels, Belgium
             \and
             Hamburger Sternwarte, Gojenbergsweg 112, 21029 Hamburg, Germany 
             \and
             Aix-Marseille Univ., CNRS, CNES, LAM F-13388, Marseille, France
             \and
             Université Côte d’Azur, Observatoire de la Côte d’Azur, CNRS, 1248
Laboratoire Lagrange, Bd de l’Observatoire, CS 34229, 06304 Nice 1249
Cedex 4, France
             \and
            INAF – Osservatorio Astrofisico di Torino, Via Osservatorio 20, 10025 Pino Torinese, TO, Italy
             \and
             Universität Potsdam, Institut für Physik und Astronomie,
Karl-Liebknecht-Str. 24/25, 14476 Potsdam, Germany
              \and
            Aperio Software Ltd., Insight House, Riverside Business Park,
Stoney Common Road, Stansted, Essex, CM24 8PL, UK
             \and
             Laboratoire Univers et Particules de Montpellier, Univ Montpellier, CNRS, Montpellier, France
             \and
             INAF - Osservatorio Astrofisico di Catania, via S. Sofia 78, 95123
Catania, Italy\\
Dipartimento di Fisica e Astronomia ""Ettore Majorana"", Università
di Catania, Via S. Sofia 64, 95123 Catania, Italy
             \and
             Dpto.\ de Inteligencia Artificial, UNED, c/ Juan del Rosal 16, 28040
Madrid, Spain
             \and
             Sorbonne Universit\'e, CNRS, UMR7095, Institut d’Astrophysique
 de Paris, 98bis bd. Arago, 75014 Paris, France 
            \and
            Institute of Astronomy, University of Cambridge, Madingley Road, Cambridge CB3 0HA, UK
            \and
            INAF - Osservatorio di Astrofisica e Scienza dello Spazio di Bologna, via Piero Gobetti 93/3, 40129 Bologna, Italy
            \and
            Mullard Space Science Laboratory, University College London, Holmbury St Mary, Dorking, Surrey, RH5 6NT, UK
            \and
            Instituto de Astrof\'isica de Canarias, E-38205 La Laguna, Tenerife, Spain
            \and
            Universidad de La Laguna, Dpto. Astrof\'isica, E-38206 La Laguna, Tenerife, Spain\\
             }

   \date{Received x/2026; accepted y/2026}

 
  \abstract
   {Given the unprecedented scale of the \Gaia\ data set, this article discusses the compilation and implementation of synthetic stellar libraries that provide both computational feasibility and high interpolation accuracy in the derivation of astrophysical parameters from \Gaia\ XP and RVS data.}
   {The model-based framework adopted by the \Gaia\ Data Processing and Analysis Consortium (DPAC) is described. It is used to derive stellar parameters for tens to hundreds of millions of stars.}
   {We provide basic properties of the libraries for different classes of stars used by \Gaia\ DPAC Coordination Unit (CU) 8, devoted to the extraction of Astrophysical Parameters, as well as the rest of the \Gaia\ Consortium. The libraries address relevant physical effects (e.g.\ dust, convection, departures from local thermodynamic equilibrium in the line formation, stellar winds) in a classical-model setting. Much of the stellar-parameter space is covered by two or more libraries, allowing for direct comparisons and assessment of input-physics uncertainties. Such comparisons were extensively done in \Gaia\ Data Release (DR) 3.\\ The synthetic libraries are used to parametrize \Gaia\ spectra throughout most of the parameter space.
   By making the libraries available, users of \Gaia\ data can reproduce specific library implementations and trace their potential biases in specific scientific applications.}
   {The compiled stellar libraries support multiple \Gaia\ data-analysis pipelines, contributing to the generation of \Gaia catalog products and enabling a broad range of scientific applications, in \Gaia\ DPAC and the community at large.}
   {}

   \keywords{Stars: atmospheres -- stars: fundamental parameters -- surveys -- techniques: photometric -- techniques: spectroscopic -- methods: data analysis 
               }

\authorrunning{Korn et al.}

   \maketitle
%

\section{Introduction}

The ESA space mission \Gaia\ \citep{2016A&A...595A...1G,2018A&A...616A...1G,2023A&A...674A...1G} is an all-sky astrometric mission. The satellite also has spectrophotometric and spectroscopic instruments onboard which, apart from improving the astrometry by providing colour-dependent corrections and completing the phase-space information with line-of-sight velocities, enable the collection and analysis of significant astrophysical information \citep[e.g.][]{Babusiaux2018}. One of the main challenges of the \Gaia\ data sets is their sheer size: spectrophotometry (hereafter XP) is collected for all sources, several hundred million of which have sufficient signal-to-noise ratios for detailed analysis. The spectroscopy performed by the Radial Velocity Spectrometer (hereafter RVS) is of sufficient quality to derive radial velocities and astrophysical parameters (APs) for tens of millions of stars. Even in the 2020s, analysing such large data sets remains a formidable computational task.

Data-driven approaches have become very popular in stellar-characterization work \citep[e.g.][]{Ness2015}. By focusing on extracting information directly from the data, such approaches do require a set of stars with labels known from fundamental measurements (often called benchmark stars) or have a training phase based on model-based inferences. Sets of such benchmark stars have been compiled (see \cite{Casamiquela2026} and references therein) as part of the work of the \Gaia\ Data Processing and Analysis Consortium (DPAC), but the number of such stars is too low to properly sample the Hertzsprung-Russell diagram. The gap is currently filled by spectroscopic surveys covering hundreds of thousands of stars \citep{Buder2021,Gilmore2022}. Building on one such large-scale spectroscopic survey \citep{Abdurrouf2022}, machine-learning approaches have gone beyond what the \Gaia\ DPAC has derived from \Gaia\ data, both in terms of accuracy \citep{Andrae2023} and APs \citep{Li2024}. Data-driven approaches are also used in some \Gaia\ DPAC analyses, e.g.\ in the Discrete Source Classifier \citep{Delchambre2023,Jamal2026}.

The construction of stellar input libraries for \Gaia\ is the product of a sustained, multi-institutional effort spanning nearly two decades. The \Gaia\ DPAC was established in 2006, seven years before the satellite
launch, to build the ground-segment infrastructure needed to transform raw telemetry into science-ready catalogs. Within this structure, Coordination Unit 8 (CU8) took responsibility for extracting astrophysical parameters, including effective temperatures, surface gravities, metallicities and elemental abundances, from the spectrophotometric and spectroscopic data collected by \Gaia. This effort involves more than a dozen institutions across Europe, each contributing expertise in stellar-atmosphere modelling, spectral synthesis or large-scale data analysis.

A central and deliberate decision made by CU8 from the outset was to adopt a multi-library strategy for astrophysical-parameter extraction. Rather than selecting a single stellar-atmosphere code as the definitive reference, the team maintained multiple independent libraries, each computed with a different model-atmosphere code and each representing distinct choices in the underlying physics. This decision was motivated by the need for scientific transparency. Synthetic spectra computed at identical stellar parameters but
produced by different codes differ in systematic ways, reflecting genuine modelling uncertainties: different equations of state, different opacity tables, different treatments of convection and chemical equilibrium. By preserving and publishing the results from all
models, CU8 ensures that users of \Gaia\ data can trace the model dependence of derived parameters and make informed judgments about the reliability of astrophysical inferences. This approach converts what would otherwise be a hidden source of systematic error into a quantifiable and openly documented characteristic of the data products.

The \Gaia\ libraries played a first important role during the period from 2006 to 2014, when they were developed and prepared to support the training and validation of DPAC's data-processing algorithms ahead of their application to actual  \Gaia\ observations. A key aspect of this effort was not simply the availability of synthetic spectra, but also their conditioning to match the characteristics and requirements of \Gaia's onboard instruments. Once the processing algorithms and associated libraries had been established, the libraries could be updated, refined or extended as needed.
This historical context is important when discussing the \Gaia\ effort in relation to the broader development of synthetic spectral libraries. Several libraries were developed in parallel outside the \Gaia\ Consortium, each addressing specific scientific needs. Relevant examples include the works of \cite{Bertone04}, \cite{Blanco-Cuaresma19}, and \cite{lancon21} alongside references given therein. The recent review of stellar spectral libraries by \cite{coelho26} provides a useful entry point for placing the \Gaia-related developments in a broader context.

In this paper, we discuss the model-based approach to AP determination adopted by the \Gaia\ DPAC and the specific requirements imposed by its unprecedented scale where APs must be derived for tens to 100s of millions of stars. This volume of data places stringent constraints on the construction and use of stellar model libraries, particularly regarding the need to interpolate efficiently and accurately between model spectra. The APs of an observed star will never coincide exactly with a grid point in a synthetic library. Instead, the corresponding spectrum must be estimated by interpolating between neighbouring models. Although this is straightforward for a single star, it becomes a critical computational challenge when repeated hundreds of millions of times. 

Within the Apsis (Astrophysical ParameterS Inference System) framework \citep{2013A&A...559A..74B,2018A&A...616A...8A,2023A&A...674A..26C,DR4-DPACP-237}, forward-modelled stellar spectral energy distributions (SEDs) are used to compare with the observed \Gaia\ data. A set of atmospheric parameters --~fundamentally effective temperature, surface gravity and metallicity~-- defines a synthetic spectrum, while the complete collection of synthetic spectra forms a multidimensional model grid.
During the ana\-lysis, the APs are iteratively adjusted until the synthetic spectrum provides the best match to the observed \Gaia\ spectrum. Assuming that measurement errors in the Gaia spectra are random, or have been corrected during data processing, the differences between the model and observed spectrum are quantified in terms of $\chi^2$. Some Apsis modules perform this comparison for hundreds of millions of stars, thereby imposing technical requirements to ensure computational feasibility. In particular, the GSP-Phot module (General Stellar Parametrizer -- Photometry, i.e.\ using XP data) relies on linear interpolation over stellar model grids \citep{2023A&A...674A..27A}. From a computational perspective, this approach outperforms most other interpolation or smoothing methods, such as splines and neural network emulators.
 From an accuracy perspective, however, linear interpolation errors scale with the square of the grid's step size, meaning that linear interpolation requires rather finely spaced model grids. 
This requirement motivated the computation of dedicated grids with dense coverage of the relevant parameter space (see Sect.~\ref{inputlibs}).

\begin{figure*}[!htpb]
\centerline{\includegraphics[width=1.8\columnwidth]{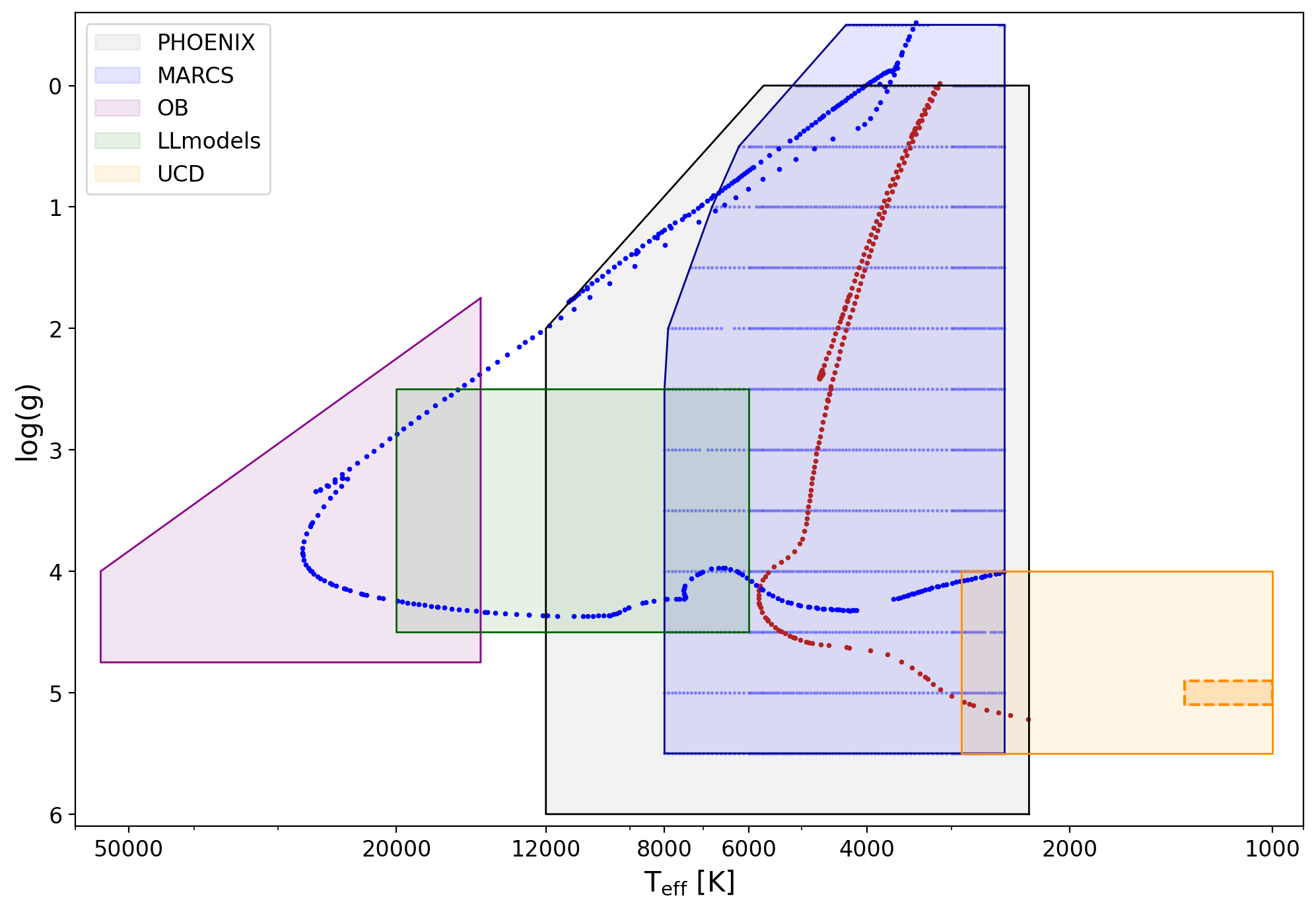}}
\caption{Overview of the Kiel-diagram coverage in terms of the grids of synthetic spectra used to simulate XP spectra, for solar metallicity. For the MARCS library (blue-shaded area), we highlight the sampling by marking every combination of \teff\ and \logg\ included in the library. To guide the eye, we overplot two isochrones from the PARSEC library (see text for details), for log\,Age [yr] =10 (red dots) and 7 (blue dots). This highlights the large parameter space covered by the synthetic spectra. The WR library (see Sect.~\ref{CMFGEN}) is not shown. The darker yellow box within the UCD grid indicates the models actually used.} \label{fig:FGKM.overview}
\end{figure*}

There are several aspects to combining and utilizing grids of model fluxes, which proved to be problematic. First, the grids are not rectangular, as a glance at  Fig.\ \ref{fig:FGKM.overview} shows. This is a natural consequence of the Eddington luminosity which limits the stability of stellar models at high temperatures and low gravities. Depending on the implementation of the ana\-lysis code, this may have computational consequences. Similar problems can arise from gaps in otherwise regular grids, often related to convergence issues in the model-atmosphere code used for a given library. Efforts were made to fill these holes with actual models (time-consuming) or to interpolate the missing models from neighboring ones (accepting some loss of fidelity, see \cite{Sordo2011} for test results).

Furthermore, the combined grids will inevitably be inhomogeneous: synthetic spectra computed by different codes at the same stellar parameters will differ for various reasons, many of them historical and ultimately related to modelling choices, and at boundaries between grids where, for the same reason as above, discontinuities will arise. While code-comparison studies have been conducted sporadically \citep{2008A&A...486..951G,2012A&A...547A.108L}, there is often no right or wrong here: results differ because the models implement slightly different physics (e.g.\ different equations of state, different opacity tables, different versions of mixing-length theory). Differences in results when using different grids provide a quantitative view of modelling uncertainties, as shown in \cite{2023A&A...674A..27A} for Apsis module GSP-Phot analysing XP spectra. Such multiple-library analyses of the same stars are thus scientifically valuable. In DR4, we have less multiple analyses than in DR3 (see Sect. \ref{inputlibs} for the libraries used in DR4). We make the libraries available for documentation of the work done by DPAC and to enable the community to conduct multi-library comparisons.

\begin{table*}
    \centering
\caption{Parameter ranges of the stellar libraries discussed in this paper. }
\begin{tabular}{cccccccc}
    Model-atmosphere code & XP or & Spectral & \teff & $\log g$ & [M/H] & released & Section\\
    (/line-formation code) & RVS & types & [K] & [cgs] & [dex] & with DR4 & link \\
    \hline
    MARCS & XP & FGKM & 2500 -- 8000 & $-$0.5 -- 5.0 & $-$5.0 -- 0.25 & yes &\ref{MARCSXP}\\
    {\tt NewEra} \phx\ & XP & AFGKM & 2300 -- 12\,000 & 0.0 -- 6.0 &  $-$4.0 -- 0.5 & no &\ref{Phx} \\
    LLmodels & both & BAF & 6000 -- 20\,000 & 2.5 -- 4.5 & $-$1.5 -- 1.5 & yes (XP) &\ref{LL} \\
     TLUSTY/SYNSPEC & both & OB & 7\,000 -- 55\,000& 1.75 -- 4.75& $-$1.0 -- 0.3 & yes (RVS) & \ref{OBgrid} \\
     CMFGEN & both & O(WR) & 30\,000 -- 100\,000 & 3.0 -- 5.2 & n.a. & no & \ref{CMFGEN} \\
     BT-Settl & XP & MLT &  1000 -- 4000 & $-$0.5 -- 5.5 & $-$4.0 -- 0.5 & yes & \ref{UCD} \\
     MARCS/Turbospectrum & RVS & FGKM & 2600 -- 8000 & $-$0.5 -- 5.5 & $-$5.0 -- 1.0 & yes &\ref{MARCSRVSCU8}\\
     ATLAS/Turbospectrum & RVS & BA & 8500 -- 15\,000 & 0.5 -- 5.0 & $-$0.5 -- 0.25 & yes & \ref{ATLAS} \\
     MARCS/BSYN for ESP-CS & both & FGKM & 2500 -- 8000 & $-$0.5 -- 5.0 & $-$5.0 -- 1.0 & yes (RVS) & \ref{MARCS-CS} \\
     MARCS/BSYN for CU6 & RVS & FGKM & 2500 -- 8000 & $-$0.5 -- 5.0 & $-$5.0 -- 1.0 & yes & \ref{MARCS-CU6}\\
     \hline
\end{tabular}\\
\tablefoot{ESP-CS: CU8 module ``Extended Stellar Parametrizer -- Cool
Stars''; n.a.: WR stars are H-poor, thus traditional [M/H] is not applicable. 
}
\end{table*}

Finally, we address the decision not to use state-of-the-art cool-star atmosphere models that incorporate a hydrodynamic treatment of convection, thereby avoiding mixing-length theory and its shortcomings. Grids of such three-dimensional (3D) models have been available for about a decade \citep[e.g.][]{2013A&A...557A..26M}, 
but their coverage of the parameter space is too sparse for \Gaia\ applications, which require the determination of stellar parameters for the very large number of RVS and XP sources. Nonetheless, the 3D STAGGER solar model has been used to compute the RVS solar spectrum and assess its ability to reproduce the main spectral lines of elements Fe\,I, Ca\,II and Si\,I \citep{2008sf2a.conf....3B, 2008JPhCS.130a2001B}. 
This analysis leads to the main conclusion that 
laboratory oscillator strengths agree well (to within 0.1 dex) with values derived from 3D simulations,
whereas the semi-empirical values available in databases such as the Vienna Atomic Line Database (VALD)
can be innacurate, with discrepancies as large as 1 dex \citep{2006MNRAS.372..609B}. The Ca\,II triplet lines exhibit only modest discrepancies in their cores, which may be attributed to residual non-local thermodynamic equilibrium (NLTE) effects. In the present work, we employ 1D hydrostatic MARCS model atmospheres because computing synthetic spectra based on 3D STAGGER models over an extensive stellar parameter grid would be computationally prohibitive. Nevertheless, a limited number of 3D synthetic spectra have been computed for validation purposes (see below). Consequently, the synthetic spectra presented here are expected to bear the imperfections associated with the absence of a realistic 3D atmospheric structure.

\section{The stellar libraries}
\label{inputlibs}

The paper is structured as follows: in Sect. \ref{inputlibs}, we present the ten stellar libraries used by the \Gaia\ Consortium, specifically CU6 (``Spectroscopic Processing'') and CU8 (``Astrophysical Parameters''), describing each library individually. We also discuss the derived grid of bolometric corrections. Sect. \ref{simulations} describes how the stellar flux libraries are processed to generate calibrated spectra that can be directly compared with the spectrophotometric observations collected by \Gaia. This processing accounts, for example, for the effects of interstellar extinction on the shape of the stellar continuum which is treated as an additional forward-modelled parameter. Sect. \ref{ScienceHighlights} briefly discusses a selection of validation science cases that can be addressed using the stellar libraries and \Gaia\ DR4 data, while Sect. \ref{Conclusion} provides an outlook on the use of these models within the \Gaia\ mission and beyond.

The following sections describe the individual stellar libraries used in the scientific work of CU6 and CU8 since the establishment of the Gaia Data Processing and Analysis Consortium (DPAC) in 2006. 
To ensure that all libraries were produced in a consistent format (e.g.\ wavelength range, spectral resolution and flux units), we prepared a technical note, the Interface Control Document (hereafter ICD\footnote{Th\'evenin et al., Gaia DPAC Public Technical Notes: GAIA-C8-SP-OCA-FT-002, available at \url{https://www.cosmos.esa.int/web/gaia/public-dpac-documents}}) which specifies the requirements that library providers had to follow when generating spectra for XP and RVS processing. In addition to specifying the output format, the ICD defines a standardized header that records how each library was constructed, including, for example, the effective temperature and surface gravity, adopted solar reference  composition, the type of model atmospheres used, the assumed stellar mass and other relevant input assumptions. An example of the format of ICD-compliant library files is given in the Appendix. 

Several additional stellar libraries were produced and delivered but were ultimately not used to derive results for any \Gaia\ releases (DRs). These are STAGGER 3D spectra (Chiavassa, Nice observatory, see \cite{Chiavassa2018} for 3D RVS), WR stars (Hamann, Potsdam U), sdOB stars (Heber, Bamberg U), RSGs (Josselin, Montpellier U), White Dwarfs (Koester, Kiel U) and NLTE RVS (Korn, Uppsala U). These libraries are not presented in the COSMOS online repository\footnote{\url{https://www.cosmos.esa.int/web/gaia/dr4-grids-of stellar-fluxes-used-to-derive-astrophysical parameters}}. However, they may be available upon request from their respective providers. Finally, we acknowledge that France Allard (1963-2020) was working on an update of a new \phx grid for \Gaia\ until her premature death. Her scientific spirit lives on in her models (see Sect. \ref{UCD}).

\subsection{MARCS for XP fluxes}
\label{MARCSXP}

The MARCS suite of model atmospheres was adopted for the generation of XP low-resolution spectra for stars of spectral types F to M. The MARCS code generates hydrostatic (no mass-loss) flux-constant model atmospheres with one-dimensional geometry (plane-parallel or spherical) under the assumption of local thermodynamic equilibrium (LTE). Convective energy transport is implemented via mixing-length theory \citep{1965ApJ...142..841H}.
Radiative flux is considered in great detail, with many continuous absorption and scattering processes and atomic and molecular line data compiled from many sources.
The Rosseland optical depth scale of the models covers the range from 100 to $10^{-5}$.
Radiative flux is computed from $130$\,nm to $20\,\mu$m (vacuum wavelengths)
with a logarithmically constant wavelength spacing corresponding to $\lambda / \delta\lambda= 20,000$.
Further details of the model atmosphere calculations and data sources are given in \cite{2008A&A...486..951G}.
The models are equivalent to those available via http://marcs.astro.uu.se/, but they show finer spacing in effective temperature (see below).

As a by-product of the model calculation, monochromatic surface fluxes are produced.
The wavelength sampling does not resolve the stellar line spectrum which
results in statistical sampling noise as  investigated in \cite{2008PhST..133a4003P}. 
XP spectra are assembled by integration of the surface fluxes and given as
physical surface flux (W/m$^2$/nm) following the requirements laid out in the stellar-library ICD.
They cover the wavelength range 300-1100\,nm with 0.1\,nm resolution and effective temperatures 
2500 (25) 4000 (50) 6000 (100) 8000\,K where the numbers within parentheses are temperature steps.
The surface gravities $\log g$ (with $g$ in cgs units) cover $-0.5$ (0.5) +5.0 and the overall metallicities [Fe/H]\footnote{We adopt the standard square-bracket notation throughout this paper: [Fe/H] = log ($n$(Fe)/$n$(H)) $-$ log ($n$(Fe)/$n$(H))$_\odot$ where $n$(X) is the number density (cm$^{-3}$) of element X and the symbol $\odot$ refers to the Sun.[Fe/H] and [M/H] are used synonymously to refer to the stellar metallicity.} $-5.0$ (1.0) $-3.0$ (0.5) $-1.0$ (0.25) +0.25 with two choices of $\alpha$-element abundances (0.0 and 0.4 dex) for models with subsolar metallicities. The solar iron abundance is assumed to be $\log\varepsilon$(Fe)= $\log (n{\rm (Fe)} / n{\rm (H))} + 12 =$ 7.45.
This finer grid resolution in \teff\ is an improvement over earlier MARCS grids in order to reduce systematic errors when used in linear interpolation \citep[e.g.][]{2023A&A...674A..27A}.\footnote{For linear interpolation, the error bound scales quadratically with the grid resolution, such that reducing the stepsize in, say, effective temperature from 100\,K down to 25\,K results in factor 16 lower interpolation errors.} Finer spacing in the other grid parameters would have been desirable, but was not implemented. 

From the above calculations, one grid is constructed with a rise of $\alpha$-element abundances towards lower metallicities mimicking the abundance trends found in the Galactic thin and thick disk.
The microturbulence parameter is adopted to be 1.0\,km/s for dwarfs ($\log g \geq 3.5$)
and 2.0\,km/s for giants ($\log g <$ 3.5) which are computed in spherical geometry assuming a stellar mass of 1\,M$_\odot$. This unrealistic mass assumption has consequences for the \Gaia\ simulations discussed in further detail in Sect.\ \ref{simulations}.
The surface-flux samples were smoothed by a Gaussian profile with a FWHM of 0.3\,nm.
The grid potentially covers almost 33000 models, of which some 5000 are not realized due to problems with
convergence of the model atmospheres or unphysical model-parameter combinations.

{
The MARCS-model surface fluxes are not resolved spectra but flux samples with a wavelength spacing corresponding to $R={\lambda/\delta\lambda}=20,000$ meaning that spectral lines are not resolved. Their use to estimate surface fluxes therefore gives results with a statistical sampling noise. In a wavelength bin the noise amplitude is inversely proportional to the square root of the number of wavelength points in the bin. \cite{2008PhST..133a4003P} investigated the model-flux sampling noise in the MARCS solar-model SED. The lowest curve in Fig.~2 of \cite{2008PhST..133a4003P} shows how the noise standard deviation varies with wavelength with $n_{\rm Plez}=33$ wavelength points per bin. $\sigma_{\rm Plez}$ is around 10\% at 350 nm, 5\% at 400 nm, 2.5\% at 500 nm and stays around 1.5\% beyond 700 nm. The line density and thus the sampling noise increase rapidly towards shorter wavelengths, which explains the above trend with wavelength. 

We now scale these numbers to the case of MARCS fluxes used for comparison with Gaia XP observations. In their calibration of Gaia XP data, \cite{Montegriffo2023} derive Gaia spectral FWHM resolution as a function of wavelength for externally calibrated spectra. The wavelength and spectral resolution give the spectral bin width, $\lambda/R_\lambda$, and yield the number of MARCS flux sample points $n_{\rm XP}$ per bin (these range between 250 and 910). Finally, the estimated sampling noise per Gaia observed resolution bin is computed as SQRT$(n_{\rm Plez}/n_{\rm XP})*\sigma_{\rm Plez}$. For BP we thus find a noise level of around 2.6\% at 350 nm, 1.4\% at 390 nm, 1.1\% at 430 nm, decreasing to 0.35\% at 630 nm. For RP we arrive at 0.6\% at 640 nm decreasing to 0.4\% at 980 nm. 

Because of the sampled nature of the published MARCS fluxes, we caution about the use of these without substantial wavelength binning. Their 0.1 nm ICD-compliant wavelength step means that the number of flux samples per bin is lower than in the case of XP computed above. It varies between 7 at 300 nm and 2 at 1100 nm resulting in noise amplitudes between 25\% and 7\% at these respective wavelengths in the solar case.
}

In recent years, an extension to infrared  fluxes for comparison with observed infrared fluxes from the Wide-field Infrared Survey Explorer (WISE) were provided. Their main use is in helping to break the degeneracy between stellar effective temperature and line-of-sight extinction inherent to optical (spectro)photometry. 
The predicted WISE fluxes are given with a step of 10\,nm from 2.5 to $20\,\mu$m. Since the MARCS surface fluxes do not extend beyond $20\,\mu$m, only three of the four WISE filters are covered: W1, W2 and W3.

Finally, we draw the reader's attention to the way in which MARCS surface flux models are tabulated. For spherical models ($\log g <$ 3.5), the surface flux depends on the radius adopted, which must therefore be specified. The adopted radius corresponds to the Rosseland optical depth $\tau_{\rm Ross}$\,=\,1 (the depth at which the effective temperature and surface gravity model are defined). However, if one is interested in the flux at the top of the atmosphere ($\tau_{\rm Ross} = 10^{-5}$ out to which the flux integration is performed), then one needs to refer to a correspondingly larger radius. Owing to the spherical extension of the atmospheres, particularly in supergiants, the surface flux per unit area at this outer radius can be tens of percent lower than the reference value taken at some depth further inside (e.g. optical depth $\tau_{\rm Ross}$ = 1). In the online repository for \Gaia\ software tools and data, a file tabulating the ratio of the two relevant radii ($R(\tau_{\rm Ross}$=10$^{-5}$)/$R(\tau_{\rm Ross}$=1)) for each MARCS model is provided. Dividing the tabulated fluxes by this ratio squared places them on the same absolute scale as the \phx\ fluxes discussed in the next subsection.

\subsection{PHOENIX for XP fluxes}
\label{Phx}

The \phx\ models and synthetic spectra used for the XP fluxes provided for DR4 are
described in \cite{2025A&A...698A..47H}. The hydrostatic LTE models are
computed in spherical symmetry for $2300\,{\rm K} \le T_{\rm eff} \le 12\,000\,{\rm
K}$ (with $100\,{\rm K}$ steps below $8000\,{\rm K}$ and $200\,{\rm K}$ steps above
$8000\,{\rm K}$), $0.0\le {\logg} \le 6.0$ (with steps of $0.5$ dex) for a
number of metallicities from $+0.5$ to $-4.0$ and $\alpha$ element variations from $-0.2$ to $+1.2$ for a total of 37438 models. The solar iron abundance is assumed to be $\log\varepsilon$(Fe)$_\odot$ = 7.50.
The equation of state (ACES) is solved for 839 species (84 elements, 289 ions, 249 molecules,
217 condensates) and for convection the mixing length approximation is used
with the mixing length parameter varying with the method used in
\cite{2013A&A...553A...6H}.  The data for atomic lines are taken from
\cite{2017CaJPh..95..825K} and the molecular line data is compiled from
\cite{2018Atoms...6...26T}. 

All models and spectra are calculated in spherical symmetry and conserve the
prescribed luminosity for the given set of stellar parameters.  Each model is assigned a
mass following the procedure in \cite{2013A&A...553A...6H}, the mass range 
thus varies from about $0.16$ to $8.6$ solar masses. This is
particularly important for low surface gravities ($\logg<3.0$) where the relative extension of the model atmospheres quickly increases and 
the effects of spherical radiative transfer become significant, influencing both the wavelength-dependent center-to-limb variation and the 'apparent effective temperature' of the emergent spectrum.

The provided XP fluxes are computed from high sampling rate synthetic spectra
\cite[cf.\ table 3 in][]{2025A&A...698A..47H} by convolution with a Gaussian
kernel of FWHM of 1\,\AA. The data is converted into
the units specified in the \Gaia\ stellar-library interface-control document (ICD) and
saved in the appropriate format. For an example, see Table \ref{neweraphx_example}. A similar procedure is used for the \Gaia\ synthetic photometry.

Previously (up to and including DR3), \phx\ models were calculated with an earlier version of the \phx\ code \cite[see][]{2005ESASP.576..565B}. The model grid had coverage (and spacing) similar to the current grid: $3000\,{\rm K} \le T_{\rm eff} \le 10\,000\,{\rm K}$, $-0.5\le {\logg} \le 5.5$ for metallicities from $-2.5$ to $+0.5$. The solar iron abundance was assumed to be $\log\varepsilon$(Fe)$_\odot$ = 7.50. This is the grid made available in the online repository of \Gaia\ DR4.

For DR4, neither the old nor the new model grid is used, as problems with the NLTE treatment of the Balmer lines were identified late in the data processing. Consequently, DR4 does not include the parameterization based on \phx\ models. The new \phx\ models will be used in DR5 (currently scheduled for 2030).

\subsection{LLmodels for XP and RVS}
\label{LL}

The LLmodels used for XP and RVS consist of a grid of stellar atmosphere models and corresponding synthetic flux distributions computed for normal 
B-F type stars as well as upper main-sequence chemically peculiar stars. Only the grid for chemically normal stars is described here. These models are intended to support the analysis of \Gaia\ XP (BP/RP) and RVS observations by providing consistent theoretical predictions across the relevant wavelength ranges.

The model atmospheres were calculated with the LLmodels code \citep{Shulyak2004}, which computes one-dimensional, plane-parallel, hydrostatic stellar atmospheres under the assumption of local thermodynamic equilibrium (LTE). In contrast to traditional approaches relying on opacity distribution functions or sparse opacity sampling, this code performs a direct line-by-line treatment of bound-bound opacity. Synthetic fluxes are evaluated over the entire wavelength range at each iteration using a sufficiently fine wavelength step to resolve individual spectral lines. This methodology enables an accurate representation of the atmospheric structure, particularly in the outer layers, and allows flexible treatment of arbitrary chemical compositions. More details on the development of the code and its application to different astrophysical problems can be found in \citet{Kochukhov2005,Kochukhov2009,Khan2007,Shulyak2007,Shulyak2010}.

The LLmodels grid spans effective temperatures from 6000 to 10\,000~K in steps of 250~K and from 10\,500 to 20\,000~K in steps of 500~K. The surface gravities cover the range $\log g = 2.50$ to $4.50$ ($g$ in cgs units) with a step of 0.25. The metallicity parameter varies between $[\mathrm{M/H}] = -1.5$ and $+1.5$ in steps of 0.5. All models were computed by assuming a microturbulent velocity of 2~km\,s$^{-1}$ and solar chemical abundances from \citet{asplund_chemical_2009} with $\log\varepsilon$(Fe)$_\odot$ = 7.50. The total number of models in this grid is 2331.

The calculations were performed in the wavelength range from 5 to 10\,000~nm, with a bound-bound opacity sampling step of 0.01~nm. Line opacity was based on extensive atomic and molecular data, including VALD line lists \citep{Ryabchikova2015} and predicted transitions \citep{Kurucz2013}. Convection was treated according to the formalism of \citet{Canuto1992} for models with $T_{\mathrm{eff}} < 10\,000$~K, while it was neglected at higher temperatures. The vertical structure of the atmospheres extends from $\log \tau_{\mathrm{Ross}} = -6.875$ to $+2.0$. 
The iterative calculations were considered to have converged once the temperature corrections in all atmospheric layers were below 1~K.

Synthetic spectra corresponding to \Gaia\ RVS and XP observations were computed from the converged model atmospheres. RVS spectra were calculated over the vacuum wavelength range 840-890~nm with a wavelength step of 0.001~nm and subsequently convolved with a Gaussian profile with a full width at half maximum of 0.003~nm. Predicted spectral lines were not included in these calculations. 

XP (BP/RP) spectra cover the wavelength range of 300 to 1100~nm. These spectra were initially calculated with a wavelength step of 0.01~nm, subsequently convolved with a Gaussian profile with a full width at half maximum of 0.3~nm, and finally resampled onto a uniform 0.1~nm wavelength grid. In this case, predicted lines were included to ensure a realistic representation of the low-resolution flux distribution. In both spectral ranges, the resulting fluxes are provided as unnormalised values in units of $\mathrm{W\,m^{-2}\,nm^{-1}}$.

\subsection{TLUSTY/SYNSPEC for XP and RVS}
\label{OBgrid}

A range of RVS and BP/RP synthetic spectra for stars with $\teff \ge$ 15\,000~K were computed under NLTE conditions using the stellar atmosphere and atomic {\sc Tlusty} models provided in the BSTAR2006 \citep{2007ApJS..169...83L} and OSTAR2002 \citep{2003ApJS..146..417L} grids. The program {\sc Synspec46} \citep{2017arXiv170601859H} was then used to calculate the flux in the \Gaia\ spectral domains\footnote{Details on the sampling and resolving power are the same as for the other libraries.}. Initially, we adopted the spectral line list and atomic data supplied with {\sc Tlusty} and {\sc Synspec46}. Then, we updated and completed these data by cross-matching the list with the VALD\footnote{\url{http://vald.astro.uu.se/}} and NIST\footnote{\url{https://physics.nist.gov/PhysRefData/ASD/lines_form.html}} databases. 
Although the treatment of the Stark broadening parameters for most \ion{He}{i} lines is hard-coded in {\sc Synspec46}, we initially adopted the values provided by \citet{1998A&AS..133..229T} for the 10$^3$D-3$^3$P transition at $\lambda$858.4~nm. While the spectral line is strongly blended with the hydrogen Paschen 14 line, it is usually spectroscopically resolved in B4 to B0 supergiant stars. To model the line profiles of the higher members of the Paschen series, we adopted the line profiles computed by \citet{1996PhST...65..183S}. When at a given temperature and electron density no correspondence was found, the values provided in {\sc Synspec46} were used.


The mesh of spectra is identical to the one adopted by the input atmosphere-model grid. Different  metallicities were considered, in each case selecting the closest available atmosphere in terms of metallicity. Here, metallicity means the abundance scaling factor relative to the solar chemical composition \citep{2009ARA&A..47..481A} of all elements heavier than helium. Accordingly, the solar iron abundance is assumed to be $\log\varepsilon$(Fe)$_\odot$ = 7.50. The provided RVS/XP fluxes are computed from high sampling rate synthetic spectra by convolution with a Gaussian kernel to produce spectra of $R$ = 300,000/90,000 and a sampling of 0.001\,nm/0.1\,nm, in accord with the ICD format.

The {\sc Synspec}/{\sc Tlusty} grids are used by module ESP-HS (Extended Stellar Parametrizer -- Hot Stars) to derive the astrophysical parameters of O-, B-, and A-type stars through the fitting of the BP/RP and the RVS spectra with synthetic spectra. To improve the homogeneity of the RVS spectral grid, we extended it to lower effective temperatures. These additional RVS synthetic spectra were computed using {\sc Synspec} under the assumption of LTE, with the same atomic data, but using ATLAS model atmospheres \citep{2003IAUS..210P.A20C}.

\subsection{CMFGEN for Wolf-Rayet stars}
\label{CMFGEN}

Wolf-Rayet (WR) stars have important stellar winds, with most of the spectral lines and continuum formed in that wind.
We therefore required a stellar atmosphere modelling code that includes the stellar wind. We chose to use 
the CMFGEN code
\citep[][version 18mar07]{1998ApJ...496..407H}. This code assumes spherical symmetry and solves the equations
of statistical equilibrium in non-LTE.
WR stars also exhibit abundances that differ significantly from solar values. Depending on the specific type, they may be completely hydrogen-free and  primarily composed of helium.

We did not attempt to construct a complete grid of models encompassing all possible WR stars. We limited the grid
to the WNL stars, which still contain hydrogen. We fixed the helium abundance to $N_{\rm He}/N_{\rm H}=0.975$. 
The velocity law in the stellar wind is given by a so-called $\beta$ law:
\begin{equation}
\varv(r)= \varv_0 + (\varv_\infty-\varv_0) \left(1-\frac{R_*}{r}\right)^\beta, \nonumber
\end{equation}
where we fixed the velocity at the base of the wind to $\varv_0 = 100$ km\,s$^{-1}$, and the
terminal velocity of the wind to $\varv_\infty = 1000$ km\,s$^{-1}$ and set $\beta=1$. 

The stellar winds of WR stars are known to be clumped 
\citep[e.g.][]{2020ApJ...903..113C},
and this effect is also included in the CMFGEN code. The wind material is assumed to be concentrated only in a fraction of the total volume
(described by the volume filling factor $f_{\rm V}$). We adopt a filling factor of $f_{\rm V}=1.0$ (i.e no clumping) at the wind
base, reaching $f_{\rm V}=0.25$ in the outer region of the wind.  

The CMFGEN code requires \teff, \logg, $\varv_\infty$, $\dot{M}$ and $f_{\rm V}$ as input (where $\dot{M}$ is the mass-loss rate in M$_\sun$\,yr$^{-1}$). However, in studying WR stars, it is a standard practice to characterize the model using two primary parameters $T_*$
(the temperature at Rosseland optical depth = 20) and $R_{\rm t}$
(the transformed radius)
\citep[rather than $T_{\rm eff}$ and $\log g$;][-- hereafter HG04]{2004A&A...427..697H}. The transformed radius is defined as:

\begin{equation}
	R_{\rm t}=R_* \left(\frac{\varv_\infty/2500}{\dot{M}/\sqrt{f_{\rm V}}/10^{-4}} \right) ^ {2/3},
	\label{eq transformed radius}
\end{equation}
where $R_*$ is the radius at the Rosseland optical depth = 20 and other symbols have been introduced previously.
WR stars with similar values for these parameters will have very similar
spectra. Consequently, the calculated model grid can also be applied to other combinations of $\varv_\infty$, $\dot{M}$ and $f_{\rm V}$.

The various models in this grid have the parameter values listed
in Table~\ref{Table:WRmodels}.
For the grid of models we calculated we used the HG04 numbering scheme. A model is specified by
"$nn-mm$", where $nn$ is the point on the grid in $\log T_*$ and $mm$ is the point on the grid in $\log R_{\rm t}$.
Once the $nn-mm$ value is chosen, the associated values $\log T_*$  and $\log R_{\rm t}$ 
are as in 
HG04\footnote{See \url{https://www.astro.physik.uni-potsdam.de/PoWR} for an updated version. Additional grid for OB-type stars are available at this address as well.}. 
With the fixed value for $\varv_\infty$, and $f_{\rm V}$, the corresponding
$\dot{M}$ can be derived from Eq.~\ref{eq transformed radius}.

The CMFGEN fluxes were calculated for both the 
low-resolution XP spectra and the medium-resolution RVS spectra at a resolving power of 300,000.
The fluxes are given in units of Jansky, at an assumed distance of 1 kpc.
We converted these fluxes to $F_\lambda$ in units of
W m$^{-2}$ nm$^{-1}$ at 10 pc distance, using:
\begin{equation}
F_\lambda =	10^{-26} \pi F_{\rm CMFGEN} \left(\frac{1000}{10}\right)^2 \frac{c}{\lambda^2}, \nonumber
\end{equation}
where $\lambda$ is the wavelength in nm and $c$ is the speed of light in nm/s. In contradiction with one of the ICD requirements, the reference distance of 10 pc was chosen, instead of the stellar radius. This is because a specific radius for a given model would seem to limit the models to that specific radius, while Eq.~\ref{eq transformed radius} makes clear that any model can be applied to different values of the radius, as long as the transformed radius is the same. This grid was ultimately not used by any Work Package to produce Gaia-archive output.

\subsection{BT-Settl for XP fluxes of ultracool dwarfs}
\label{UCD}


Ultracool dwarfs (UCDs) are defined as stars and brown dwarfs of spectral types later than M7 \citep{1997AJ....113.1421K}, including also the L, T and Y types. UCD spectra contain features that reflect the physical and chemical processes in their atmospheres. Some of the most important are the vertical atmospheric energy balance, departures from equilibrium chemistry, and the cloud formation and evolution, which affects the molecular composition of their atmospheres. UCDs are characterized
by strong and wide potassium lines in the optical and water,
methane, and ammonia absorption bands in the near-IR \citep[see][among others]{Kirkpatrick_1999,1999AJ....118.2466M,Burgasser_2002,2017ASInC..14....7B,2026arXiv260422012G}.
The formation of silicate dust in late M- and L-type dwarfs results in the occurrence of a greenhouse effect in their atmospheres. As described in \cite{2014IAUS..299..271A}, at optical wavelengths cloud formation has
the effect of causing sedimentation of important opacity sources like TiO, VO and CaH, while dust scattering depresses the optical pseudo-continuum. The transition between the L- and T-types is characterized by the sinking of the cloud layers below the photosphere, which results in the optical being dominated by alkali
absorption lines. The methane bands begin to form in the $W_1$ and $K$ bands, as well
as ammonia bands in the $H$ and $W_3$ bands \citep{2005ARA&A..43..195K,2015ARA&A..53..279M}. 

BT-Settl atmosphere models \citep[][]{allard_models_2012,2014IAUS..299..271A} are a collection of synthetic spectra computed with the PHOENIX code \citep{hauschildt_parallel_1997, allard_model_2003, allard_k-h2_2007, allard_model_2011, allard_progress_2013, barber_high-accuracy_2006}. They come in different versions, and we focus here on those using the abundances derived by \cite{caffau_solar_2011}: BT-Settl CIFIST assuming $\log\varepsilon$(Fe)$_\odot$ = 7.52. The model spectra have a constant sampling in wavelength of 0.01\,nm in the optical. In the published ICD format, they are resampled at 0.1\,nm.
The BT-Settl models include a dust model, initially based on the prescription of \cite{rossow_cloud_1978}, to describe the formation, sedimentation and condensation of various species in the atmosphere. The corresponding opacities are taken into account during the radiative transfer computation. The Settl model was later updated to match the results from 2D radiation hydrodynamic (RHD) simulations \citep{freytag_role_2010, allard_models_2012,baraffe_new_2015}. 
Although there exist several versions of the BT-Settl models that have been used to characterize stellar and substellar objects, the CIFIST version is often preferred, as it includes updated opacities and mixing treatments, and better describes low-temperature objects \citep{bonnefoy_library_2014}. These models have recently been used to interpret James Webb spectra of young brown dwarfs \citep{2024AJ....167..168M}.

In the \Gaia\ DPAC, the work package dedicated to the characterization of { Ultra Cool Dwarf stars is the Extended Stellar Parametrizer -- Ultra Cool Dwarfs (ESP-UCD)} in CU8. Given the red and faint spectra of UCDs, ESP-UCD makes use only of the RP spectra. As illustrated in Fig. 5 of \cite{2023A&A...669A.139S}, the BT-Settl models fail to reproduce the details of the observed RP spectra at least between spectral types M7 and L8. This precludes the use of synthetic spectra as the sole source of labeled examples for training the regression models aimed at predicting physical parameters of UCDs. For the prediction of effective temperatures, the adopted approach is to construct a semi-empirical training set with observed \Gaia\ spectra for a set of templates constructed starting with the \Gaia\ Ultra-Cool Dwarf Sample \citep[GUCDS; see the series of papers starting with][]{2017MNRAS.469..401S} and synthetic spectra from the BT-Settl library for {effective temperatures $\teff \leq 1350$\,K (corresponding to spectral types L7/L8). The BT-Settle library is thus only used for the restricted \teff\ range of 1000 -- 1350\,K and only for solar metallicity and dwarf-like $\log g$ values (4.9\,-\,5.1).}

We cannot apply the same semi-empirical approach to the prediction of surface gravities or metallicities because there are not enough sources observed by \Gaia\ with literature-based estimates of these parameters to adequately and densely cover the relevant parameter space. As part of our efforts to estimate these parameters, we have attempted to construct a calibrated training set based on the observed RP spectra of a sample of high signal-to-noise ratio sources that are clearly located on the main sequence. 



In addition to the CIFIST project grid\footnote{\url{https://phoenix.ens-lyon.fr/Grids/BT-Settl/CIFIST2011/}}, we tested the latest BT-Settl models which extend the available parameter space to new metallicities and \(\alpha\) abundances ({Derek Homeier, unpublished)}. It has been used to characterize the properties of M dwarfs and to investigate the effects of metallicity and \(\alpha\) abundance in the optical wavelength range \citep{hejazi_chemical_2020, hejazi_chemical_2022, zhang_m_2023}. However, systematic discrepancies in the \Gaia\ RP wavelength range persist. More recent synthetic libraries such as those compared in \cite{Lueber_2023} or \cite{2026AJ....171..198M} will be considered as alternatives for \Gaia\ DR5.

\subsection{MARCS for RVS spectra used in CU8 module GSP-Spec}
\label{MARCSRVSCU8}

The analysis of the RVS spectra performed by the { General Stellar Parametrizer -- Spectroscopy (GSP-Spec). The}
GSP-Spec module \citep{GSPspecDR3} provides the effective temperature, surface gravity, mean metallicity ([M/H]), and
chemical composition: [$\alpha$/Fe] content and up to 21 individual chemical abundances (N, Na, Mg, Al, Si, P, S, Cl, K, Ca, Ti, Cr, Fe (and Fe\,II), Ni, Sr, Zr, Ce, Nd, Sm and Hf; up from 12 in DR3: N, Mg, Si, S, Ca, Ti, Cr, Fe,
Ni, Zr, Ce, Nd) for tens of millions of stars.
The synthetic spectra grid is at the heart of the GSP-Spec
model-driven parameterization methods: MATISSE 
{ (MATrix Inversion for Spectral SynthEsis)} \citep{Recio06} and GAUGUIN { (optimization algorithm using a local Gauss–Newton method), see } \cite{Albert12} and \cite{Recio16}.

The spectra computation is extensively described in \citet[][see their Sect.~4]{GSPspecDR3}. It follows the strategy presented in \cite{AMBRE12} for the AMBRE Project \citep{AMBRE13}.
The spectra cover the parameter space of the FGKM spectral types:
$T_{\rm eff}$ from 2600 to 8000~K and $\logg$ from $-$0.5 to 5.5, 
over a wide range of chemical composition ([M/H] from $-$5.0 to +1.0~dex, [$\alpha$/Fe] from 
$-$0.4 to +0.8~dex and individual chemical abundances from $-$2.0 to +2.0~dex around the solar values).
The spectra are computed by adopting the MARCS model atmospheres \citep{2008A&A...486..951G} 
and an updated version of the line list from \cite{Contursi21} that includes new molecular-line data.
The radiative transfer equation
is solved with the Turbospectrum code \citep{Plez2012,2023A&A...669A..43G} at high-spectral resolution ($R\sim$\,300 000)
over the whole RVS wavelength range, adopting the solar abundances from \cite{Grevesse07}. The solar iron abundance is thus assumed to be $\log\varepsilon$(Fe)$_\odot$ = 7.45. Minor updates of this grid were implemented for the DR4 analysis and are presented in \cite{DR4-DPACP-265}.

For a number of reasons, this library is not maintained and published in ICD-compliant format. On top of that, the many individual-abundance variations are not computed for the whole spectrum, but only for the relevant features. The Readme file published online together with the library files specifies the exact format. The grid published together with DR4 is somewhat reduced in parameter-space coverage: \teff\,=\,3600-8000\,K and $\log g$ = 0.5-5.5. Comparatively few stars analysed by GSP-Spec fall into the parts not covered.

\subsection{ATLAS for RVS spectra}
\label{ATLAS}
The ATLAS code was used to calculate atmosphere models for stars with spectral types A (8500\,K  $\leq$ \teff\ $\leq$ 10,000\,K) and late B (10,000\,K $\leq$
\teff\ $\leq$ 15,000\,K).
The grid of RVS spectra is primarily used as templates for accurate radial
velocity measurements
within CU6 (``Spectroscopic Processing'').
This grid of spectra is primarily used as templates for accurate 
radial velocity measurements within CU6 (``Spectroscopic Processing''). It extends the MARCS grid of template RVS spectra to 
\teff values above 8000 K, and has been incorporated into the CU6 STARNORMALS library of template spectra { of stars without chemical abundance anomalies} under the identification ATLAS-BRASS where BRASS is for The Belgian Repository of fundamental Atomic Data and Stellar Spectra (A-B-grid). 
The BRASS\footnote{see \url{http://brass.sdf.org/}} project is an international collaboration program, coordinated by the Royal Observatory of Brussels (ROB), 
aimed at assessing the quality of atomic input data in theoretical spectrum calculations \citep[see][\citet{2019A&A...624A..60L}]{2019Atoms...7..105L}. { It used the Turbospectrum v12 code for the theoretical spectrum calculations in LTE.}
For BRASS, a large grid of atmosphere models of K- to B-type stars was converged using the linux port of the ATLAS9 code 
\citep{2004MSAIS...5...93S}. This grid served as the starting point for the convergence of the A–B grid at predefined astrophysical parameters with the aim of ensuring maximum consistency with the MARCS grid for cool stars. The high consistency between 
both template grids was essential to avoid model-dependent effects in the radial velocity measurements when cross-correlating 
the theoretical with observed RVS spectra. 

The A-B-grid covers the effective temperatures Teff from 8500 K to 15\,000 K in steps of 500 K, for surface gravities log$g$ 
from 0.5 to 5.0 (log $\rm cm\,s^{-2}$) in steps of 0.5. The ATLAS one-dimensional atmosphere models are steady state and 
assume hydrostatic and radiative equilibrium. They are converged with a maximum of 15 iterations in LTE for 72 model layers in 
plane-parallel geometry. The (standard) mixing-length parameter $l$/H is equal to 1.25 (H is the pressure scale height) for 
convective transport, where the contribution of the turbulence pressure is neglected in the equation of state, and without overshoot. 
The depth-independent turbulence velocity (vturb) in the models is set to 1 $\rm km\,s^{-1}$ for log$g$ $\geq$ 3.5, and 2 $\rm km\,s^{-1}$ 
for log$g$ $<$ 3.5. This results in 86 atmosphere models calculated for 4 mean metallicities [M/H] of $-$0.5, $-$0.25, 0.0, 
and $+$0.25 (dex), totaling 344 models with [$\alpha$/Fe] fixed to 0.0 for all. The Rosseland mean optical depth in the  models typically ranges from $\rm 10^{-7}$ to $\rm 10^{2}$ for gas kinetic temperatures increasing from $\sim$5000 K to $\sim$35\,000 K. 

The solar { metal} abundances of \citet{1998SSRv...85..161G} (GS98) are used as the default metallicity of [M/H]=0.0 (note that it was discussed and agreed with CU8 to not use the more recent 
\cite{Grevesse07} solar-abundance scale). The new opacity distribution functions of \citet{2003IAUS..210P.A20C} are 
used (based on the new $\rm H_{2}O$ line list of \citet{1997JChPh.106.4618P}, and provided online at F. Castelli'{}s website\footnote{\url{https://wwwuser.oats.inaf.it/fiorella.castelli/}}) for 
each combination of vturb of 1 $\rm km\,s^{-1}$ or 2 $\rm km\,s^{-1}$ with the four different metallicity values. We adopted the "new H2O BIG" files calculated without $\alpha$-elements enhancement. We also used the new Rosseland mass absorption coefficient files provided for the different metallicities ("kapp" files). Note that the sets of new ODFs and absorption coefficients 
are also based on the GS98 solar abundance scale.

The RVS flux spectra are calculated with LTE radiative transfer in plane-parallel geometry using the input A-B-grid of 344 models.
They are supplied in absolute emergent surface flux values ($\rm W\,m^{-2}\,nm^{-1}$), and in continuum normalized 
(relative) fluxes with .abs and .rel suffix file names, respectively. The wavelength scale ranges from 840 nm to 890 nm 
in steps of 0.001 nm (sampled in 50\,001 wavelength bins). The spectra are calculated for a spectral resolution of $R$\,=\,250\,000 on
the vacuum wavelength scale. A fixed Gaussian broadening convolution of FWHM=0.003 nm is applied to all spectra without adding any rotational broadening. { The spectra adopt the GS98 solar reference metallicity of 7.50, with a modified hydrogen mass fraction of 0.704 and a helium mass fraction of 0.280, to ensure consistency with the input atmosphere models}. The element abundance values ([X/H]) for C, N, O, Ne, Na, Mg, Al, Si, S, K, Ca, Cr, Fe, and Ni 
employed in the synthetic spectrum calculations are also written in each spectrum file according to four mean metallicity values.   

The same atomic data in the RVS wavelength region used for the MARCS spectra have been adopted for the ATLAS spectra. 
The same spectral lines in the input RVS line lists have been replaced by the atomic data for the MARCS spectra, also using the 
same solar isotopic abundance fractions. The MARCS input line list for cool stars has also been supplemented with ionic lines 
for simulating the spectra of hotter stars. An in-depth investigation was performed by comparing the RVS ATLAS and MARCS spectra for 
\teff = 7500 K, log$g$ = 4.5 cgs, vturb = 2.0 $\rm km\,s^{-1}$ and [M/H] = 0.0 using plane-parallel models. The test showed  overall excellent agreement between both spectra, which validated the use of the ATLAS grid extension of the template spectra for radial-velocity measurements in CU6.

\subsection{MARCS for RVS in CU8 module ESP-CS}
\label{MARCS-CS}

The synthetic spectra used for the chromospheric activity parameterization are based on MARCS model atmospheres \citep{2008A&A...486..951G}, which were computed under the assumptions of hydrostatic equilibrium, local thermodynamic equilibrium (LTE) and radiative equilibrium. For RVS processing, the MARCS/BSYN\footnote{BSYN is the original line-formation code connected to MARCS. A public version derived from it is Turbospectrum \citep{Plez2012}.} library covers effective temperatures from 2500 to 8000\,K, surface gravities between $\log g=-0.5$ and $5.0$ and metallicities spanning $-5.0 \leq \mathrm{[M/H]} \leq +1.0$. Plane-parallel atmospheres are adopted for dwarf stars ($\log g\geq3.5$), while spherical models are used for giants ($\log g\leq3.0$), with microturbulent velocities of 1 and 2 km s$^{-1}$, respectively. The grid includes the standard Galactic variation of $\alpha$-element abundances with metallicity together with additional synthetic spectra computed for several $\Delta[\alpha/\mathrm{Fe}]$ values around the standard composition. Some abundances were adjusted relative to the ones used in \cite{2008A&A...486..951G} and partial pressures were recomputed to reflect this. The solar iron abundance was assumed to be 7.50.
Spectral synthesis incorporates an extensive and continuously updated atomic and molecular line list, including the principal absorbers within the RVS wavelength range (845--872 nm), such as Ca, Fe, TiO, VO, FeH, CN, CH, CaH, H$_2$O and numerous isotopic species. Although the underlying MARCS library spans a substantially wider parameter space, the ESP-CS { (Extended Stellar Parametrizer -- Cool Stars)} analysis is restricted to stars with $3000 \leq T{\rm eff} \leq 7000$ K, $3.0 \leq \log g \leq 5.5$, and $-1.0 \leq \mathrm{[M/H]} \leq +1.0$, where the synthetic spectra provide a reliable representation of late-type stellar photospheres and the Ca II infrared triplet remains an effective diagnostic of chromospheric activity and accretion. The synthetic spectra were computed with high sampling, convolved with a Gaussian profile of FWHM\,=\,0.01\,nm and are tabulated with a wavelength step of 0.001\,nm.
Full details of the grid construction and the adopted line lists are provided in \cite{2008A&A...486..951G} { and the Readme file in the online repository}.

The ESP-CS module makes use of these purely photospheric spectra to account for the effects of stellar magnetic activity in the Ca II infrared triplet (IRT), following the methodology described by \cite{2023A&A...674A..30L}. 
Rather than modifying the atmospheric structure itself, the MARCS spectrum is used as a reference inactive photosphere. For each star, a synthetic template is obtained by linear interpolation in $T_{\rm eff},\log g,\mathrm{[M/H]}$ and subsequently convolved with the projected rotational velocity ($v\sin i$) measured by RVS. The observed spectrum is then compared with this inactive template, and the residual flux in the cores of the three Ca II IRT lines is interpreted as the excess emission (or absorption) produced by chromospheric heating or, in very young stars, by mass accretion. This excess is quantified through an activity index based on
the integrated residuals between the observed and template spectra, which is further converted into the chromospheric flux ratio $R'_{\rm IRT}$ after accounting for the local continuum flux predicted by the synthetic spectrum. The resulting framework provides a homogeneous activity scale across the full parameter space explored by \Gaia\ while preserving the computational efficiency required for processing millions of spectra. Details of the methodology, validation, and astrophysical interpretation are presented in \cite{2023A&A...674A..30L}.
{ Even though this MARCS library is largely identical to the one discussed in Sect.~\ref{MARCS-CU6}, it is made available as the ``HOTSPOT'' library in the online repository.}

\subsection{MARCS for RVS spectra used in CU6}
\label{MARCS-CU6}

This library has been used in DR2, DR3 and DR4 for radial-velocity determinations.
Synthetic RVS spectra have been computed for FGK-type stars
using the same MARCS model atmospheres and BSYN radiative transfer codes as those employed for the XP spectra (see Sect.\ \ref{MARCSXP}) for the following range of parameters:
$T_{\rm eff}$: 2500 $\le$ $T_{\rm eff}$ $\le$ 8000 K, with step 100 K in the range 2500-3900 K and 250 K
in the range 4000-8000 K; 
$\logg$: $-$0.5 to +5.0 dex in steps of 0.5 dex;
[Fe/H]: $-5.0$ to $+1.0$ dex in steps of 0.5 dex (not all [Fe/H] are available for all $T_{\rm eff}$, $\logg$ combinations).
For the computation of the spectra, five values of 
[$\alpha$/Fe] were used in the models: 0.0, 0.1, 0.2, 0.3, 0.4 dex and the spectra computed with four  
$\Delta$[$\alpha$/Fe]: $-$0.2, 0.0, 0.2 and 0.4 relative to the model value. 
Spectra were computed assuming a microturbulent velocity of 2~km\,s$^{-1}$ for giant stars and 1~km\,s$^{-1}$ for dwarfs. CU6 used a somewhat smaller MARCS grid than given above, in particular limited to $T_{\rm eff}$ $\leq$ 7000 K and  three values of [$\alpha$/Fe].

The resolution power of the spectra is 250\,000 over the wavelength range 840 nm to 890 nm.
The spectra have been normalized to the computed continuum. The abundances of chemical elements are scaled relative to the solar values \citep{Grevesse07}. No variation in the individual element abundances has been applied, except for metal-poor stars, where different ratios [$\alpha$/Fe] are considered. The atomic and molecular line data are taken from MARCS \citep{2008A&A...486..951G} and updates are given in the Readme file in the online repository. Some abundances were adjusted relative to the ones used in \cite{2008A&A...486..951G} and partial pressures were recomputed to reflect this. The solar iron abundance was assumed to be 7.50. The synthetic spectra were computed with high sampling, convolved with a Gaussian profile of FWHM\,=\,0.01\,nm and are tabulated with a wavelength step of 0.001\,nm.
The grid is used by CU6 to determine radial velocities and spectral broadening $v \sin i$.

{ For DR4, the MARCS-model coverage was extended with TLUSTY/SYNSPEC models (Sect.~\ref{OBgrid}) to cover a \teff\ range without gaps in the grid coverage. Earlier DRs also employed LLmodels (Sect.~\ref{LL}) and ATLAS (Sect.~\ref{ATLAS}) for CU6 analyses.}

\subsection{3D STAGGER/OPTIM3D grid for RVS spectra}
\label{3D for RVS}

{ 
\citet{Chiavassa2018} investigated the impact of three-dimensional (3D) stellar-atmosphere models on the synthesis of stellar spectra. The authors used radiative-hydrodynamical simulations from the STAGGER grid and the radiative-transfer code OPTIM3D to produce synthetic spectra for stars with different atmospheric parameters. Particular attention was given to the \Gaia\ Radial Velocity Spectrometer (RVS) wavelength range (847–871 nm). Unlike classical one-dimensional (1D) models, 3D simulations account for convective motions and the inhomogeneous structure of stellar atmospheres. The effects of convection on spectral line positions remain significant even at the spectral resolution of RVS, potentially introducing systematic shifts in radial-velocity measurements. 

Despite the scientific advantages of these more realistic models, the 3D spectral library\footnote{available at the POLLUX database: \url{https://pollux.oreme.org/collections/}} was ultimately not adopted for the Gaia RVS processing pipeline. One of the main limitations was the coarser coverage of the stellar-parameter space compared with existing 1D libraries. A sufficiently dense grid is essential for accurate interpolation and for deriving reliable quantities such as the radial velocity (VR) derivatives with respect to the stellar parameters. Such a dense 3D grid would have required substantial computational resources and time, exceeding the time scale available during the activities of the \Gaia\ DPAC. Consequently, 1D libraries remained the practical choice for operational processing, despite the potential benefits of incorporating convective 3D effects.
}

\subsection{Grids of Bolometric Corrections}

For the work on the Apsis module FLAME { (Final Luminosity Age Mass Estimator)} \citep{2026A&A...714A.344C}, the stellar surface flux must be determined across the full wavelength range. To account for the flux emitted outside the wavelength coverage of \Gaia’s passbands, a bolometric correction is defined:
\begin{equation}
    {\rm BC}_X = m_{\rm bol} - m_X
\end{equation}
for \Gaia\ passbands $X = G$, BP and RP. 

Starting from the synthetic stellar surface flux as a function of wavelength, the bolometric flux can be obtained by integrating the flux over the full wavelength range: 
\begin{equation}
    F_{\rm bol} = \int F_\lambda \, d\lambda.
\end{equation}
With $F_{\rm bol}$, $m_{\rm bol}$ can be computed using $-2.5 \log F_{\rm bol}$.

The way the \Gaia\ passbands $S(X)$ (unitless photonic response curves) are defined, the integration of the passband fluxes is performed using
\begin{equation}
    F_{X} = \int F_\lambda \, S(X) \, \lambda \, d\lambda
\end{equation}
for $X$\,=\,$G$, {\rm BP, RP}.
Fluxes $F_X$ in each passband are computed and with them the magnitudes $m_X$, $X=G$, BP, RP, again using $-2.5 \log F_X$. Finally, the BC$_X$ values are normalized to yield BC$_X$(Vega)=0 utilizing the HST STIS spectrum of Vega (version 011 from 2022\footnote{\url{https://ssb.stsci.edu/cdbs/calspec/}}). This normalization is subsequently refined during FLAME's internal scientific calibration using several independent methods (see \cite{2026A&A...714A.344C} and the online documentation associated with \Gaia\ DR4; a BC tool is also available in the COSMOS online repository\footnote{\url{https://www.cosmos.esa.int/web/gaia/dr4-bolometric-correction-tool}}).


{ IAU 2015 B2 convention establishes that $M_{\rm bol}$ (Sun) = 4.74.   We determine an absolute $G$-band magnitude for the Sun ($M_{\rm G,Sun}$) using the Gaia DR4 passbands and zeropoints. We then use the IAU 2015 B2 convention to calculate BC$_{\rm G,Sun}$, i.e. BC$_{\rm G,Sun}$ = 4.74 $-$ $M_{\rm G,Sun}$.
}

Grids of BC values, provided separately for the $G, G_{\rm BP}$ and $G_{\rm RP}$ bands, are available in the online repository for the subset of libraries for which they have been computed { (MARCS and LLmodels in DR4)}.

\section{Simulated \Gaia\ data}
\label{simulations}

A subset of the spectral libraries described in Sect.~2 are used as input to simulate internally calibrated XP spectra. The synthetic spectrum is coupled with evolutionary model parameters (see Sect.\ref{sect:evomodels}), corrected for extinction effects using the prescription outlined in Sect.\ref{sect:extinction} and passed as input to the \Gaia\ XP simulator available inside DPAC (see Sect. \ref{sect:simulator}).

\subsection{Evolutionary models}
\label{sect:evomodels}
A synthetic spectrum predicts the flux emitted per unit of surface area of a star. The main parameters required to compute this flux are the effective temperature, $\teff$, the surface gravity, $\logg$, and a prescription for the stellar metallicity. To model the observed emission from a given source, either the stellar mass or radius must be known; therefore, each synthetic spectrum needs to be coupled with stellar evolutionary models. In XP simulations for DR4, for all libraries except BT-Settl, we used PARSEC v1.2S (the PAdova and TRieste Stellar Evolution Code, \cite{Bressan12}). A very large synthetic population was generated, randomly covering the available range in $\teff, \logg$, log\,Age and metallicity (scaled solar mixture), and we coupled each synthetic spectrum (identified by $\teff, \logg$ and metallicity) with the best match in this synthetic population. As shown in Fig \ref{fig:FGKM.overview}, the parameter space covered by the synthetic spectra is significantly larger than that covered by the evolutionary models. Therefore, a flag is used to identify sources for which no “good” match is found.
For UCD stars (see Sect. 2.8), the procedure is similar, but is based on the BT Settl models \citep{allard_models_2012,2014IAUS..299..271A}.

\begin{figure}[!htpb]
\centerline{\includegraphics[width=\columnwidth]{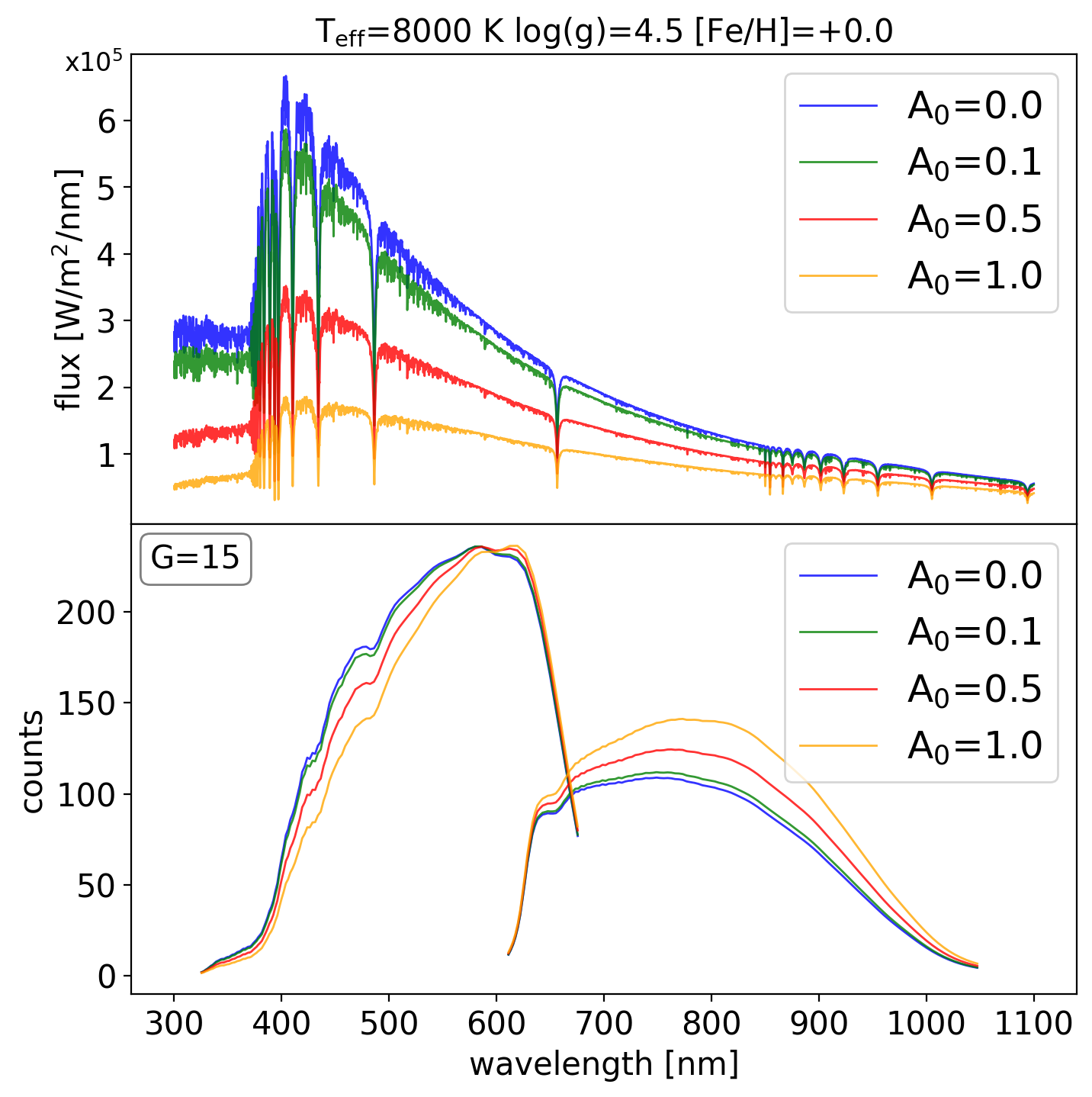}}
\caption{Effect of extinction when varying $A_0$ on a model spectrum (top panel) and on the correspondent XP simulations. We used an LLmodel having \teff=8000~K and \logg=4.5, at solar metallicity. Simulations are performed at a fixed apparent magnitude of $G$=15.}\label{fig::extinction_on_spectrum}
\end{figure}

{ 
\subsection{Effect of fixed mass for spherical models}

As mentioned in Sect.~\ref{MARCSXP}, MARCS synthetic spectra for giants ($\log g \leq 3.0$) are computed in spherical symmetry and this requires assumptions about the stellar mass. The grid used for XP simulations fixed the mass at 1\,M$_\odot$. However, when using evolutionary models, we fix the radius (and hence the mass) according to stellar evolution, i.e. the mass is not fixed. This introduces a discrepancy. 
The effect of changing the mass in the MARCS spectra is shown in Fig. ~\ref{fig::MassEffectMARCS} for a cool, evolved star at solar metallicity (\teff = 3000~K, \logg = 0.0, solar metallicity). The effects are evident in the depth of some of the spectral features, but the overall shape of the spectrum is largely unaffected by the large mass variation considered. 
In CU8 simulations, the mass (or radius, connected via the $\log g$ equation) is used only to compute the absolute magnitude of the synthetic source: the synthetic spectrum is scaled by the dimension of the star dictated by evolutionary models, and the absolute magnitude is computed by spectrum integration over the Gaia passbands. This computation fixes the distance of the simulated source, given $A_0$ and the apparent magnitude (fixed at $G$ = 15).  The absolute magnitude is used only by GSP-Phot to infer the distance and no other module is thus affected by the above-mentioned mass discrepancy. We did internal tests by fully re-simulating the MARCS library while arbitrarily fixing the mass of the synthetic sources to 1\,M$_\odot$. The effects on GSP-Phot results were negligible.

\begin{figure}[!htpb]
\centerline{\includegraphics[width=\columnwidth]{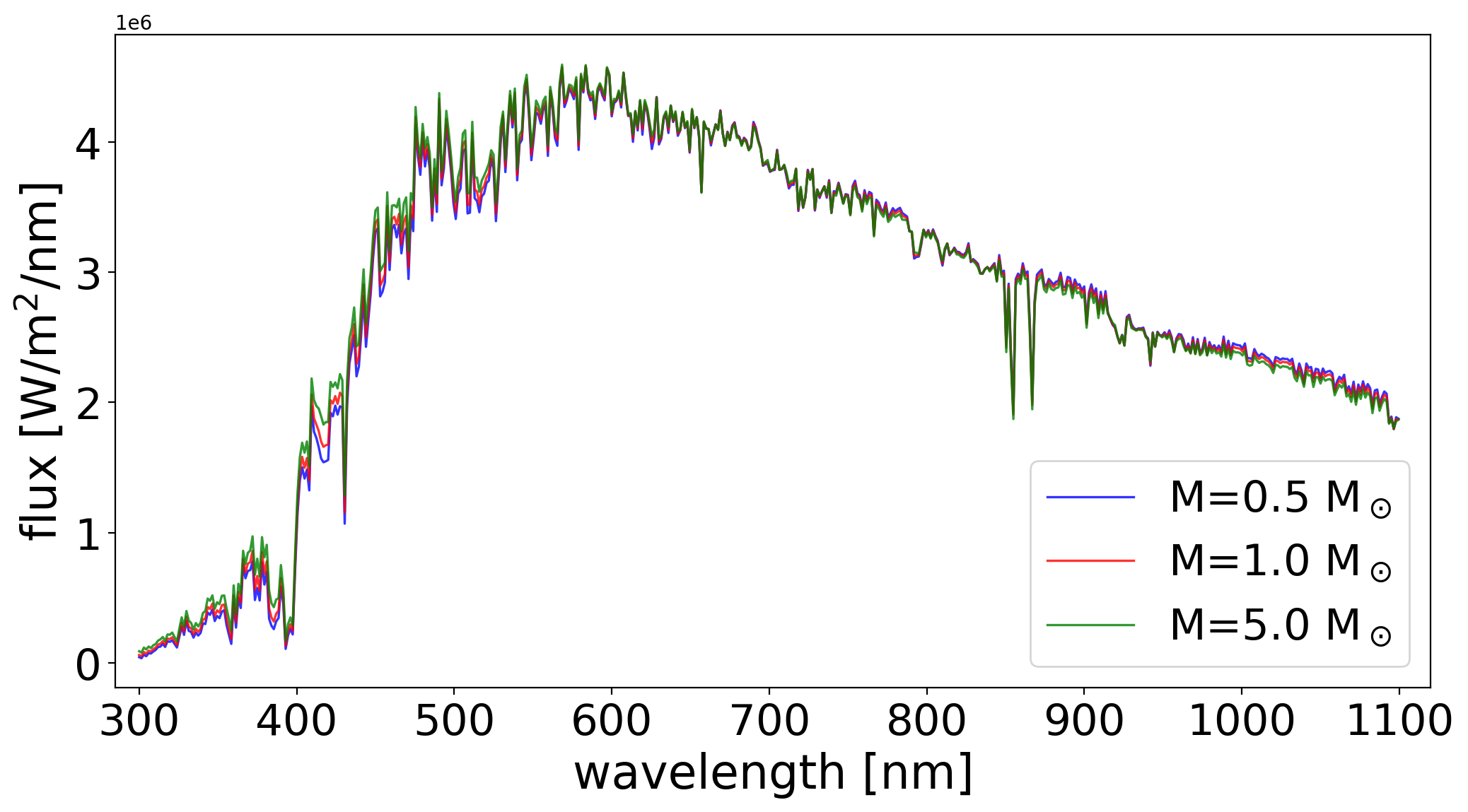}}
\caption{ Effect on MARCS spectra of changing the mass using for computing the spectrum, on a star having \teff=3000~K, \logg=+0.0 and solar metallicity. The spectra are smoothed to ease the comparison.}\label{fig::MassEffectMARCS}
\end{figure}
}

\subsection{Interstellar extinction}
\label{sect:extinction}

The light emitted by a star is attenuated by the amount of dust along its specific line of sight, while its colors become more red (as dust attenuated more the blue photons than the red ones). One of the goals of the CU8 modules is therefore to infer the extinction from the XP spectrum itself. To achieve this, extinction is applied to the input spectra using the \cite{Gordon2023} extinction curve adopted for DR4 (in DR3 the \cite{Fitzpatrick1999} extinction curve was adopted). In this formulation, extinction is modeled using two parameters: $R_0$ and $A_0$. The parameter $R_0$ represents the total-to-selective extinction ratio (with a baseline value of $R_0$ = 3.1), while the monochromatic extinction $A_0$ quantifies the amount of extinction along the line of sight. For further information on the meaning of $R_0$ and $A_0$, see the online documentation (\cite{2026gdr4.reptE....V}, Sect. 16.2.3.2) 
We used a pre-set array of $A_0$ values at fixed $R_0$ and applied this extinction curve on the input spectra, and then simulations are generated using the XP simulator (see Sect~\ref{sect:simulator}). For specific modules, we used a range of $R_0$ values.  The effect of $A_0$ variation on a spectrum is presented in Fig~\ref{fig::extinction_on_spectrum}, the top panel showing the effect on a solar-metallicity spectrum (from the LL models library) having \teff=8000~K and \logg=4.5, while the bottom panel shows the XP simulations of the same spectra. Since simulations are made at constant $G$=15, the "reddening" (i.e. the shift to red colors) is highlighted, while the top panel shows also the global dimming effect of extinction.
By comparing the original and the reddened spectrum for each value of ($R_0$, $A_0$), we quantify the effect of the extinction using spectrum integration over a set of passbands, namely $G$, $G_{\rm BP}$, $G_{\rm RP}$, $G_{\rm RVS}$, Johnson $B$ and $V$ and WISE IR passbands (only for MARCS models). These values are available to the community as part of the DR4 auxiliary data\footnote{\url{https://www.cosmos.esa.int/web/gaia/dr4-auxiliary-data}}.

\subsection{The XP simulator}
\label{sect:simulator}
To properly simulate XP spectra, a team within DPAC Coordination Unit 5 (``Photometric Processing'') has developed a XP simulator that implements the official DR4 Instrument Model and Dispersion Law, both derived from real \Gaia\ data during the external calibration process of the XP spectra. For DR3, the external calibration process is detailed in \cite{Montegriffo2023}. For DR4, the improved external calibration (calibration sample, use of synthetic photometry) is documented in \citet{DR4-DPACP-287}. The simulator itself will be made public at the time of the Data Release 4: we stress that the CU5 simulator available to the community is a fully-consistent Python porting of the simulator internally available to DPAC (written in Java).\\
The simulator takes a source spectrum as input and generates an XP spectrum (BP, RP, or both) at the desired apparent magnitude, represented by the coefficients of its linear basis expansion in terms of Gauss–Hermite polynomials. It implements an ensemble of Instrument Models, each corresponding to a viable solution from the external calibration procedure. This ensemble allows the uncertainty associated with the Instrument Model to be estimated by generating a covariance matrix for the simulated spectrum.
For operations, a model SED $\vec s$ is simulated with the full MCMC ensemble of BP/RP instrument models, $I_{\textrm{BP/RP},1}$, $I_{\textrm{BP/RP},2}$, $\ldots$, $I_{\textrm{BP/RP},N}$, from \citet{DR4-DPACP-287} and we then compute the mean BP/RP coefficients of model SED as Monte-Carlo average over all $N=1000$ samples:
\begin{equation}
\langle\vec c_\textrm{BP/RP}\rangle = \frac{1}{N}\sum_{n=1}^N I_{\textrm{BP/RP},n}\cdot\vec s
\end{equation}
The mean BP/RP model coefficients are then sampled in order to generate a sampled model spectrum.


\begin{figure}[!htpb]
\centerline{\includegraphics[width=\columnwidth]{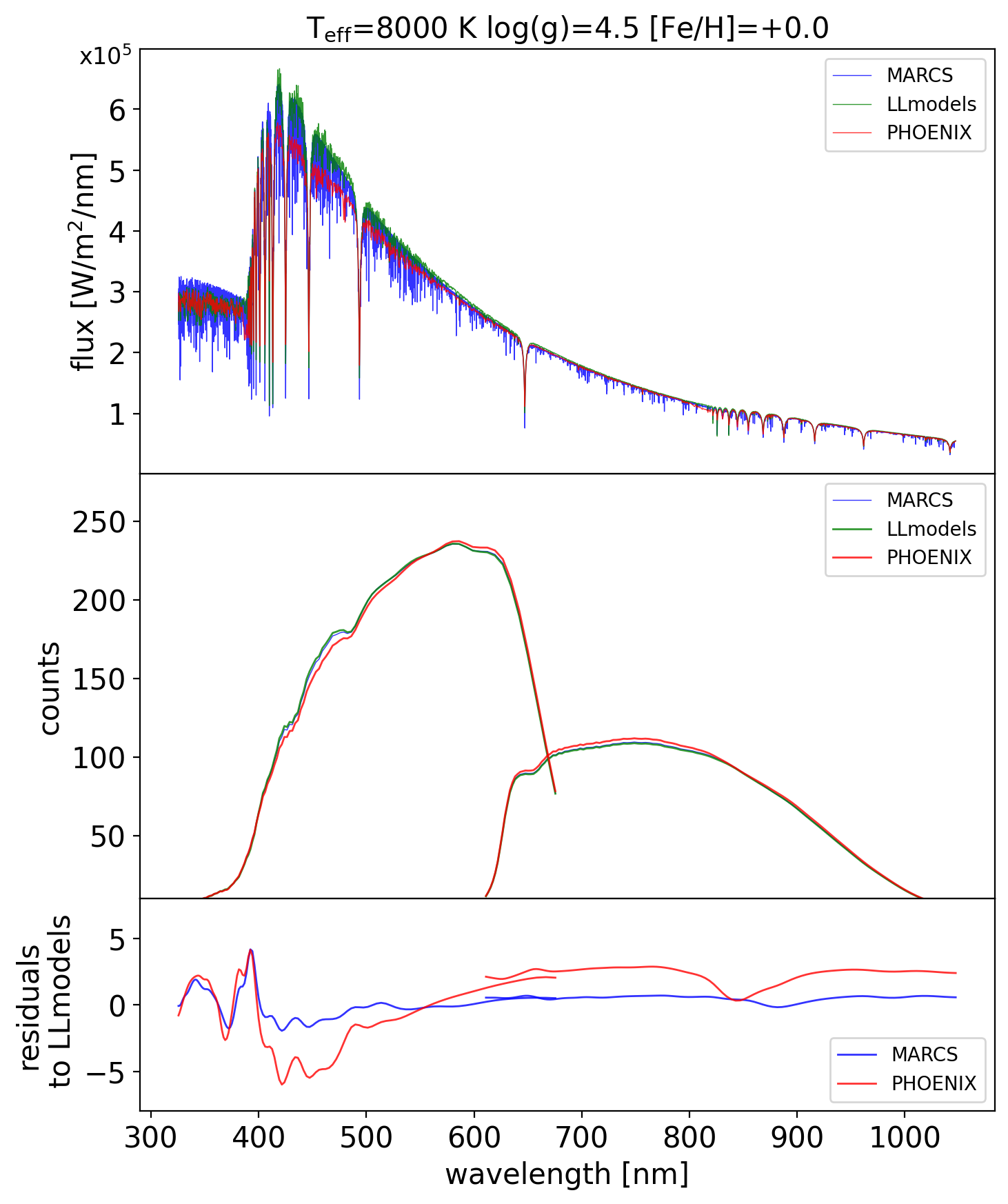}}
\caption{For a given combination of atmospheric parameters (\teff=8000~K, \logg=4.5, solar metallicity), the top panel presents the correspondent synthetic spectrum from three different libraries, namely MARCS, \phx (in the version used up until DR3, \cite{2005ESASP.576..565B}) and LLmodels. The correspondent DR4 simulations (at $G$=15) are presented in the central panel, while the bottom panel shows the per-cent residuals of the comparison between MARCS (blue) or PHOENIX (red) and the LLmodel spectrum, to better appreciate the differences among models}\label{fluxcomp}
\end{figure}

Examples of simulated spectra are shown in Fig.~\ref{fluxcomp}. While the synthetic stellar libraries show clear differences (in particular in the blue where bound-bound absorption is strong), the low-resolution XP simulations, computed at fixed apparent magnitude $G$=15, are in a better agreement. The residuals shown in the bottom panel allow to appreciate the existing differences among the model simulations, washed out by the low resolution of the XP spectra. These differences likely stem from the different opacity data used in the respective codes (the treatment of convection practically has no effect at \teff = 8000 K). As Figs.~\ref{fig::appendix_solar} to \ref{fig::appendix_B} indicate, differences between the synthetic libraries exist throughout the parameter space, as is to be expected. 

Some comparisons of models exist (comparing $T-\tau$ relations, SEDs, spectra and spectral lines, \citealp[see e.g.][]{2008A&A...486..951G,2012A&A...547A.108L}). 
With multiple sources of differences at play, making models agree is a cumbersome process of questionable scientific value{ , especially when the differences stem from (historic) scientific choices (e.g.~convective treatment following  Böhm-Vitense vs.~Henyey). However, it is valuable to quantify differences and keep in mind that they can bias one's scientific results. Analyses of benchmark stars across the Hertzsprung-Russell diagram can help. This type of work has been performed in the framework of the \Gaia\ DRs when validating modules like GSP-Phot \citep{2023A&A...674A..27A} and multi-module analysis pipelines like Apsis \citep{DR4-DPACP-237}. } 

\section{Scientific validation of the model grids}
\label{ScienceHighlights}

Several DPAC CUs spend a significant fraction of their time between \Gaia\ DRs on scientific validation of the entire analysis chain, from the input data, the simulations and  the observed \Gaia\ data to the APs to be released in the \Gaia\ archive. Below, we present two recent examples of successful validation tests for XP and RVS. 

\subsection{Stellar angular diameters from XP}

\begin{figure}
\centering
\includegraphics[width=\hsize]{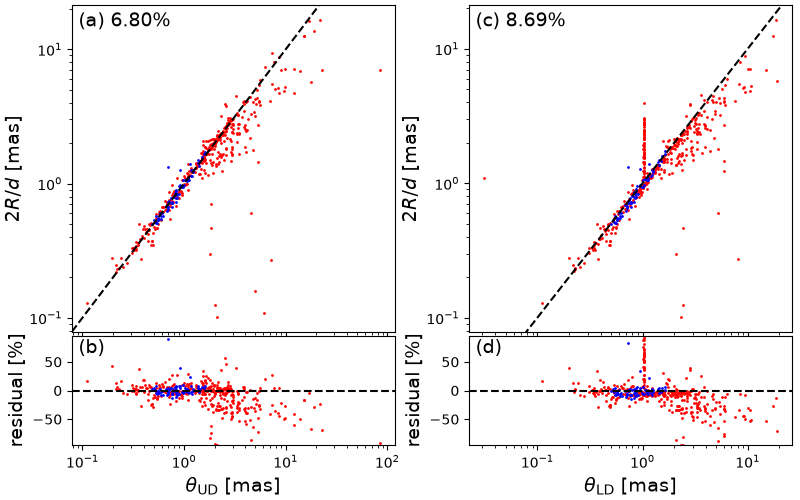}
\caption{Comparison of $2R/d$ from GSP-Phot to apparent angular diameters from ground-based interferometry of \citet{2012ApJ...746..101B,2012ApJ...757..112B,2013ApJ...771...40B} (blue dots) and \citet{2016yCat.2345....0D} (red dots). Panels (a) and (b) show apparent angular diameter assuming a uniform disk. Panels (c) and (d) show apparent angular diameters with limb darkening. Percentage numbers quote the median absolute error. GSP-Phot results are mostly based on MARCS, but also contain results from A ($\sim$10\%) and OB ($\sim$3\%).}
\label{fig:gspphot-angular-diameters}
\end{figure}

Since the stellar model SEDs are provided in such a way that they scale with $\sigma_{\rm B} T_\textrm{eff}^4$ and because XP~spectra are calibrated to absolute fluxes \citep{Montegriffo2023,DR4-DPACP-287}, the GSP-Phot module can fit the amplitude $($radius/distance$)^2$ of observed XP spectra as explained in \citet{2023A&A...674A..27A}. This makes it possible to compute apparent angular diameters via $2R/d$ for essentially all stars that have GSP-Phot results. Figure~\ref{fig:gspphot-angular-diameters} shows a comparison to ground-based interferometric measurements. The data points generally fall along the 1:1 line which is a very satisfactory result.
There is a vertical stripe in Figure~\ref{fig:gspphot-angular-diameters}b, but since Figure~\ref{fig:gspphot-angular-diameters}a contains the exact same stars without showing any such vertical feature, this is most likely an artefact in the ground-based interferometry, not in GSP-Phot.
In quantitative terms, there is an overall agreement to within 5-10\%.
If the interferometric angular diameter is larger than $\sim$2mas, GSP-Phot can systematically underestimate the angular diameter for some stars.
While there are no interferometric measurements for faint stars with high extinction, we emphasize that the tight constraints on radius is mainly due to the amplitude of the XP spectra. While GSP-Phot will misestimate stellar parameters and suffer from the temperature-extinction degeneracy, that will mainly affect the shape of XP model spectra whereas the overall flux scale and thus the XP amplitude will be much less affected. Therefore, GSP-Phot provides a catalogue of angular diameters for $\sim$1 billion stars.

\subsection{RVS spectra of confirmed solar twins}

\begin{figure*}
\centering
\includegraphics[width=0.9\hsize]{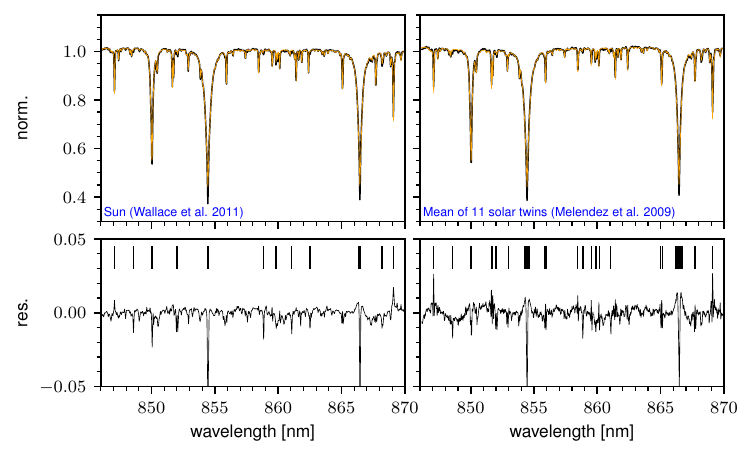}
\caption{Left panel: comparison of the solar flux atlas \citep{Wallace2011} with the MARCS RVS spectrum interpolated to $T_{\rm eff}$/$\logg$/[M/H] 5772~K/4.44/0.0 (see Sect. \ref{MARCSRVSCU8}) at RVS resolution. Right panel: comparison of the same synthetic spectrum with averaged DR4 RVS spectra of the 11 solar twins from \cite{Melendez2009}. The lower panels show difference spectra. The vertical lines indicate spectral features with residuals larger than 1\%. The overall agreement is satisfactory, with differences in the solar case also seen in the solar twins.}
\label{fig:RVSsolartwins}
\end{figure*}

Studies of solar twins -- stars with APs very close to or even indistinguishable from solar values -- have regained popularity in recent years. One reason is that they may be good targets for studying the occurrence of terrestrial planets and extraterrestrial life from an anthropocentric perspective. They are also relics of Galactic evolution and may serve as tracers of Solar-System migration within the Galactic disc \citep{2026A&A...707A.260T, 2026A&A...707L..11T}.
Another reason is that we can study small differences in properties with differential methods. Systematics otherwise introduced via models with simplified physical descriptions largely cancel. 

\cite{Melendez2009} were the first to identify small but systematic chemical-abundance differences between solar-twins and the Sun. The Sun was found to be rich in volatiles (C, N, O, S, Zn) and progressively poorer in refractory elements (e.g.\ Ba, Ti, Al, Sc, Y, Zr). This is an intriguing finding. However, the overall amplitude of the effect is rather small,  
$\leq$ 0.1 dex, requiring high resolution and high signal-to-noise ratios to be firmly detected. 

Here, we demonstrate how the average spectrum of the 11 confirmed solar twins from \cite{Melendez2009} compares with the MARCS RVS spectra used in the Apsis module GSP-Spec to estimate fundamental stellar parameters (see Sect. \ref{MARCSRVSCU8}). To set the baseline, we first compared the Kitt Peak Solar Atlas  (\cite{Wallace2011}, corrected for telluric absorption) with the MARCS RVS spectrum interpolated to the solar values: $T_{\rm eff}$/$\logg$/[M/H] 5772 K/4.44/0.0. Both spectra have very high intrinsic resolving power, but are treated to simulate the resolving power and line-spread function (LSF\footnote{Link to the DR4 RVS LSFs:\\ \url{https://www.cosmos.esa.int/web/gaia/dr4-radial-velocity-spectrometer-line-spread-functions}}) of the RVS instrument. The comparison is thus done on RVS-like spectra. As Fig. \ref{fig:RVSsolartwins} shows \citep[but see also Fig.~7 and associated text in ][]{Contursi21}, the overall agreement between the two spectra is good, but there are also systematic differences. The modelled cores of the Ca II triplet lines are too shallow (mainly a shortcoming of the treatment in LTE) while other spectral features (most of which with significant contributions from transitions in Fe\,I) also seem slightly too shallow. 
Moreover, as already discussed in \cite{Contursi21}, there are still some improvements in the atomic data that are needed to obtain an even better fit of the solar spectrum (see their Tables~2 and 5 illustrating the nice fit-quality improvement when adopting the GSP-Spec line list with most residuals becoming lower than 1\% in relative flux).

The comparison with the average RVS spectrum of the 11 solar twins is favourable as well. The number of significant departures is clearly larger, but points to similar shortcomings (systematics in the line formation or the implemented line list). The difference spectrum is a noisier version of the one for the solar case. There are, however, also features which are instrumental. Notice in particular the waviness of the continuum near the blue edge, between 846 and 850 nm. Finally, the departures in the CaT lines now even affect the inner wings which could indicate that the data processing struggles to recover the true stellar line profiles of the strongest spectral features. 

This is but a glimpse into the work needed to extract reliable APs from RVS spectra.

\section{Summary and outlook}
\label{Conclusion}
We have presented the collection of synthetic stellar libraries used for the estimation of stellar parameters within the \Gaia\ DPAC, where `stellar parameters' is considered in a broad sense and includes kinematic parameters like radial velocity, and extinction along the lines of sight. The grids are extensive and tailored to the requirements of the various broad-range analysis tasks. Some of these libraries are already publicly available, while others are released for the first time in conjunction with \Gaia\ DR4. Simulated \Gaia\ XP spectra are also provided online\footnote{\url{https://www.cosmos.esa.int/web/gaia/dr4-xp-spectral-simulations-for-astrophysical-parameter-estimation}}. These grids were specifically compiled to support the analysis of tens of millions of RVS spectra and hundreds of millions of XP spectra collected by \Gaia. As with any large-scale analysis framework, limitations and inconsistencies are present and propagate into the derived results, as discussed in \Gaia\ DRx-related publications, e.g.~\citet[]{Fouesneau2023}.

The analysis framework developed by the \Gaia\ DPAC is comprehensive in scope and designed to handle the unprecedented volume of data delivered by \Gaia. However, its complexity and scale also make the implementation of modifications and improvements a challenging and slow process. By publishing both the model libraries and the \Gaia\ simulations, we aim to enable the community to reproduce (and trace questionable) \Gaia\ results, develop alternative and improved analysis metho\-dologies and explore \Gaia-related science cases beyond those directly addressed by the \Gaia\ DPAC.

Ultimately, the full scientific potential of \Gaia\ will be realized through the research by the community using the \Gaia\ Data Releases.

\begin{acknowledgements}
The authors wish to thank the referee, Paola Coelho, for a careful analysis of the paper, the ICD document and the library files. This has helped to improve the layout and presentation of the paper. Remaining inconsistencies remain the sole responsibility of the team of authors.\\
A.J.K.\ acknowledges long-term \Gaia\ support by the Swedish National Space Agency.
A.L., Y.F., \& R.B.\ acknowledge the BELgian Federal Science Policy Office (BELSPO) for the provision of \Gaia\ financial support in the framework of the PRODEX Programme of the European Space Agency (ESA) under contract number 4000150963.
Additionally, A.L.\ acknowledges funding by the Belgian Federal Science Policy Office - Policy for Science Program Contract No. P4S/251/Gaia-BRASS. 
B.P.\ is supported in part by the French national space program, CNES.
C.B.J. and RA thank the German Space Agency DLR for several grants (50QG1403, 2102, 2605) to CBJ.
O.K.\ acknowledges support by the Swedish Research Council (grant agreement no. 2023-03667) and by the Swedish National Space Agency.
R.A.\ thanks the German Space Agency DLR for support (grants 50QG1403, 50QG2102, and 50QG2605) and gratefully acknowledges the financial support provided by the German Federal Ministry of Research, Technology and Space (BMFTR) in the framework of the Knowledge creates perspectives for the region!, for the project StStG – DZA – Aufbauphase: Deutsches Zentrum f\"ur Astrophysik, Gro\ss{}forschungszentrum in der s\"achsischen Lausitz: Aufbauphase 2026, grant number 03WSP1746.\\
This research has made use of the Astrophysics Data System, funded by NASA under Cooperative Agreement 80NSSC21M0056. This work has also made use of the services at CDS, Strasbourg Astronomical Observatory, France.\\
This work presents results from the European Space Agency (ESA) space mission \Gaia. \Gaia\ data are being processed by the
\Gaia\ Data Processing and Analysis Consortium (DPAC). Funding for the DPAC is provided by national institutions, in particular
the institutions participating in the \Gaia\ MultiLateral Agreement (MLA). The \Gaia\ mission website is
\url{https://www.cosmos.esa.int/gaia}. The \Gaia\ archive website is \url{https://archives.esac.esa.int/gaia}.
\end{acknowledgements}

%
%

\bibliographystyle{aa}
\bibliography{references,dr4-papers}

\begin{appendix}

\section{Additional figures and tables} 

\begin{table*}
\caption{Example of a {\tt NewEra} \phx model flux for BPRP (synonymous with XP) for a cool dwarf in ICD-compliant format. Row 1 specifies the properties of the model, row 2 provides the predicted surface flux in W\,m$^{-2}$\,nm$^{-1}$. Synthetic stellar library files typically contain all models for a given stellar composition ($Z=0.013372$ in this case).\\
For more details and download, see the ESA \Gaia\ COSMOS online repository ``Grids of stellar fluxes for astrophysical-parameter estimation'' (\url{https://www.cosmos.esa.int/web/gaia/dr4-grids-of-stellar-fluxes-used-to-derive-astrophysical-parameters}).} \label{neweraphx_example}

star  BPRP   PHH 20250708 02 PHOENIX1D 0 1000000 8001 300.0 1100.0 0.1 5000.0 5.0 1.0 0.0  2.4924e-01  1.3372e-02    7.50  0.00   8.43  7.83  8.69  7.60  7.51  6.34  7.50    0.75 999 999 999\\

(where the individual entries refer to: object type provider date version code fluxnorm resolution ntot lambda0 lambdaEnd
 dlambda teff logg vturb vrot y zmetal feref alphaFe cAbund
 nAbund oAbund mgAbund siAbund caAbund feAbund mass gMag bcG aV, see the Interface Control Document (available at \url{https://www.cosmos.esa.int/web/gaia/public-dpac-documents}) for further details)\\

1.7355e+03 1.1591e+03 9.5196e+02 9.9498e+02 1.2207e+03 1.7321e+03 2.1261e+03 1.8900e+03 1.3369e+03 1.1216e+03 1.4312e+03 2.0694e+03 2.2967e+03 2.1700e+03 2.3079e+03 2.3067e+03 2.0885e+03 1.8936e+03 1.5572e+03 1.1503e+03 8.5616e+02 6.4486e+02 6.9663e+02 1.1106e+03 1.4471e+03 1.4285e+03 1.3113e+03 1.6688e+03 2.8389e+03 3.9163e+03 3.9273e+03 3.2448e+03 3.1555e+03 4.4637e+03 5.7238e+03 5.5856e+03 4.8127e+03 3.4613e+03 2.1009e+03 2.0449e+03 2.7275e+03 2.8751e+03 2.5685e+03 2.6102e+03 3.3625e+03 3.8177e+03 3.5125e+03 2.7815e+03 1.9174e+03 1.8761e+03 2.5453e+03 2.9244e+03 3.6406e+03 4.5439e+03 3.9032e+03 2.8921e+03 2.9591e+03 2.9151e+03 2.0197e+03 1.3271e+03\linebreak     ...\\

(where BPRP (RVS) fluxes have been convolved with a Gaussian profile of FWHM of 0.3 nm (0.003 nm) and sampled at 0.1 nm (0.001 nm), unless otherwise stated)\\

\end{table*}

\begin{table}
	\caption{List of Wolf-Rayet models.}
	\label{Table:WRmodels}
	\begin{center}
		\begin{tabular}{rrrrrrr}
			\hline\hline
			\multicolumn{1}{c}{(1)} & \multicolumn{1}{c}{(2)}  & \multicolumn{1}{c}{(3)} &  \multicolumn{1}{c}{(4)} & \multicolumn{1}{c}{(5)} & \multicolumn{1}{c}{(6)} \\
			\multicolumn{1}{c}{No.} & \multicolumn{1}{c}{HG04}  & \multicolumn{1}{c}{log $T_*$} & \multicolumn{1}{c}{log $R_{\rm t}$} & \multicolumn{1}{c}{Radius} & \multicolumn{1}{c}{$\log \dot{M}$} \\
			& & \multicolumn{1}{c}{(K)} & \multicolumn{1}{c}{(R$_\sun$)} & \multicolumn{1}{c}{(R$_\sun$)} & \multicolumn{1}{c}{(M$_\sun$ yr$^{-1}$)} \\
			\hline
			1  & 02-05 &  4.45 &  1.60 & 18.79 & $-$5.19 \\
			2  & 02-09 &  4.45 &  1.20 & 18.79 & $-$4.59 \\
			3  & 03-05 &  4.50 &  1.60 & 14.92 & $-$5.34 \\
			4  & 03-09 &  4.50 &  1.20 & 14.92 & $-$4.74 \\
			5  & 04-05 &  4.55 &  1.60 & 11.85 & $-$5.49 \\
			6  & 04-09 &  4.55 &  1.20 & 11.85 & $-$4.89 \\
			7  & 04-13 &  4.55 &  0.80 & 11.85 & $-$4.29 \\
			8  & 05-05 &  4.60 &  1.60 &  9.42 & $-$5.64 \\
			9  & 05-09 &  4.60 &  1.20 &  9.42 & $-$5.04 \\
			10  & 05-13 &  4.60 &  0.80 &  9.42 & $-$4.44 \\
			11  & 06-04 &  4.65 &  1.70 &  7.48 & $-$5.94 \\
			12  & 06-05 &  4.65 &  1.60 &  7.48 & $-$5.79 \\
			13  & 06-06 &  4.65 &  1.50 &  7.48 & $-$5.64 \\
			14  & 06-07 &  4.65 &  1.40 &  7.48 & $-$5.49 \\
			15  & 06-08 &  4.65 &  1.30 &  7.48 & $-$5.34 \\
			16  & 06-09 &  4.65 &  1.20 &  7.48 & $-$5.19 \\
			17  & 06-10 &  4.65 &  1.10 &  7.48 & $-$5.04 \\
			18  & 06-11 &  4.65 &  1.00 &  7.48 & $-$4.89 \\
			19  & 06-12 &  4.65 &  0.90 &  7.48 & $-$4.74 \\
			20  & 06-13 &  4.65 &  0.80 &  7.48 & $-$4.59 \\
			21  & 06-14 &  4.65 &  0.70 &  7.48 & $-$4.44 \\
			22  & 06-15 &  4.65 &  0.60 &  7.48 & $-$4.29 \\
		    23  & 06-16 &  4.65 &  0.50 &  7.48 & $-$4.14 \\
			24  & 06-17 &  4.65 &  0.40 &  7.48 & $-$3.99 \\
			25  & 07-05 &  4.70 &  1.60 &  5.94 & $-$5.94 \\
			26  & 07-09 &  4.70 &  1.20 &  5.94 & $-$5.34 \\
			27  & 07-13 &  4.70 &  0.80 &  5.94 & $-$4.74 \\
			28  & 07-17 &  4.70 &  0.40 &  5.94 & $-$4.14 \\
			29  & 08-05 &  4.75 &  1.60 &  4.72 & $-$6.09 \\
			30  & 08-09 &  4.75 &  1.20 &  4.72 & $-$5.49 \\
			31  & 08-13 &  4.75 &  0.80 &  4.72 & $-$4.89 \\
			32  & 08-17 &  4.75 &  0.40 &  4.72 & $-$4.29 \\
			33  & 09-05 &  4.80 &  1.60 &  3.75 & $-$6.24 \\
			34  & 09-09 &  4.80 &  1.20 &  3.75 & $-$5.64 \\
			35  & 09-13 &  4.80 &  0.80 &  3.75 & $-$5.04 \\
			36  & 09-17 &  4.80 &  0.40 &  {3.75} & $-$4.44 \\
			37  & 10-05 &  4.85 &  1.60 &  2.98 & $-$6.39 \\
			38  & 10-09 &  4.85 &  1.20 &  2.98 & $-$5.79 \\
			39  & 10-13 &  4.85 &  0.80 &  2.98 & $-$5.19 \\
			40  & 10-17 &  4.85 &  0.40 &  2.98 & $-$4.59 \\
			41  & 11-09 &  4.90 &  1.20 &  2.37 & $-$5.94 \\
			42  & 12-09 &  4.95 &  1.20 &  1.88 & $-$6.09 \\
			43  & 13-09 &  5.00 &  1.20 &  1.49 & $-$6.24 \\
			\hline
		\end{tabular}
	\tablefoot{Column (1) gives a running number for the files,
		column (2) the code of the model as in HG04,
		column (3) the logarithm of the temperature at Rosseland optical depth 20,
		column (4) the logarithm of the transformed radius,
		column (5) the radius of the model at Rosseland optical depth 20,
		column (6) the mass-loss rate.
        The radius and mass-loss rate listed here are the ones used in the calculation of the model. But the resulting fluxes are valid for other combinations of these parameters, as long as they result in the same $T_*$ and $R_{\rm t}$ (Eq
        \ref{eq transformed radius}).}
	\end{center}
\end{table}

\begin{figure}[!htpb]
\centerline{\includegraphics[width=\columnwidth]{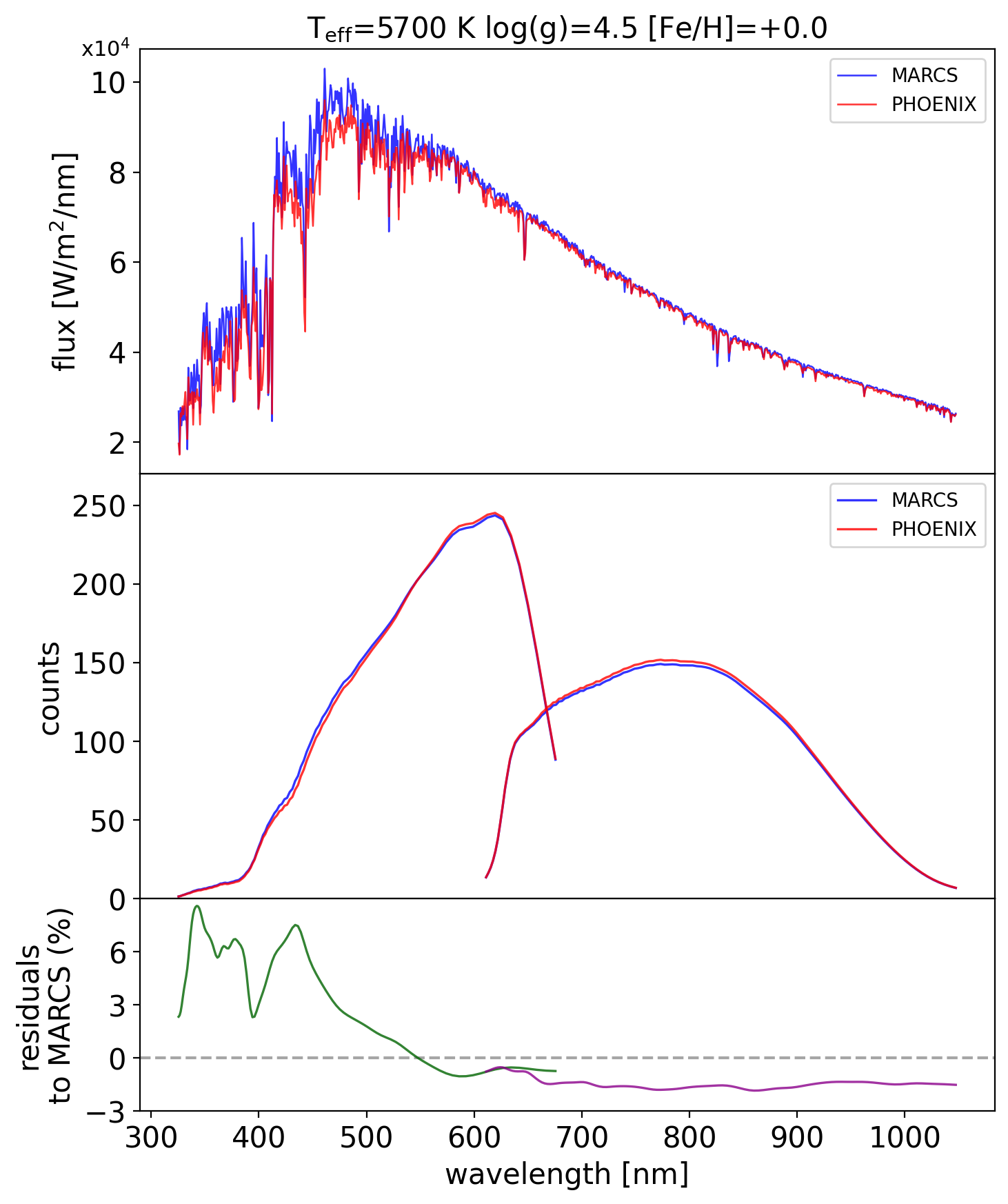}}
\caption{For a given combination of atmospheric parameters (in this figure a solar-like star, \teff\,=\,5750 K, \logg\,=\,4.5 and solar metallicity) the top panel presents the correspondent synthetic spectrum from the different libraries for the above-mentioned AP combination, namely MARCS and \phx (in the version used up until DR3, \cite{2005ESASP.576..565B}). The correspondent DR4 simulations (at $G$\,=\,15) are presented in the central panel, while the bottom panel shows the per-cent residuals of the comparison between the two simulated spectra, to better appreciate the differences among the models.} \label{fig::appendix_solar}
\end{figure}

\begin{figure}[!htpb]
\centerline{\includegraphics[width=\columnwidth]{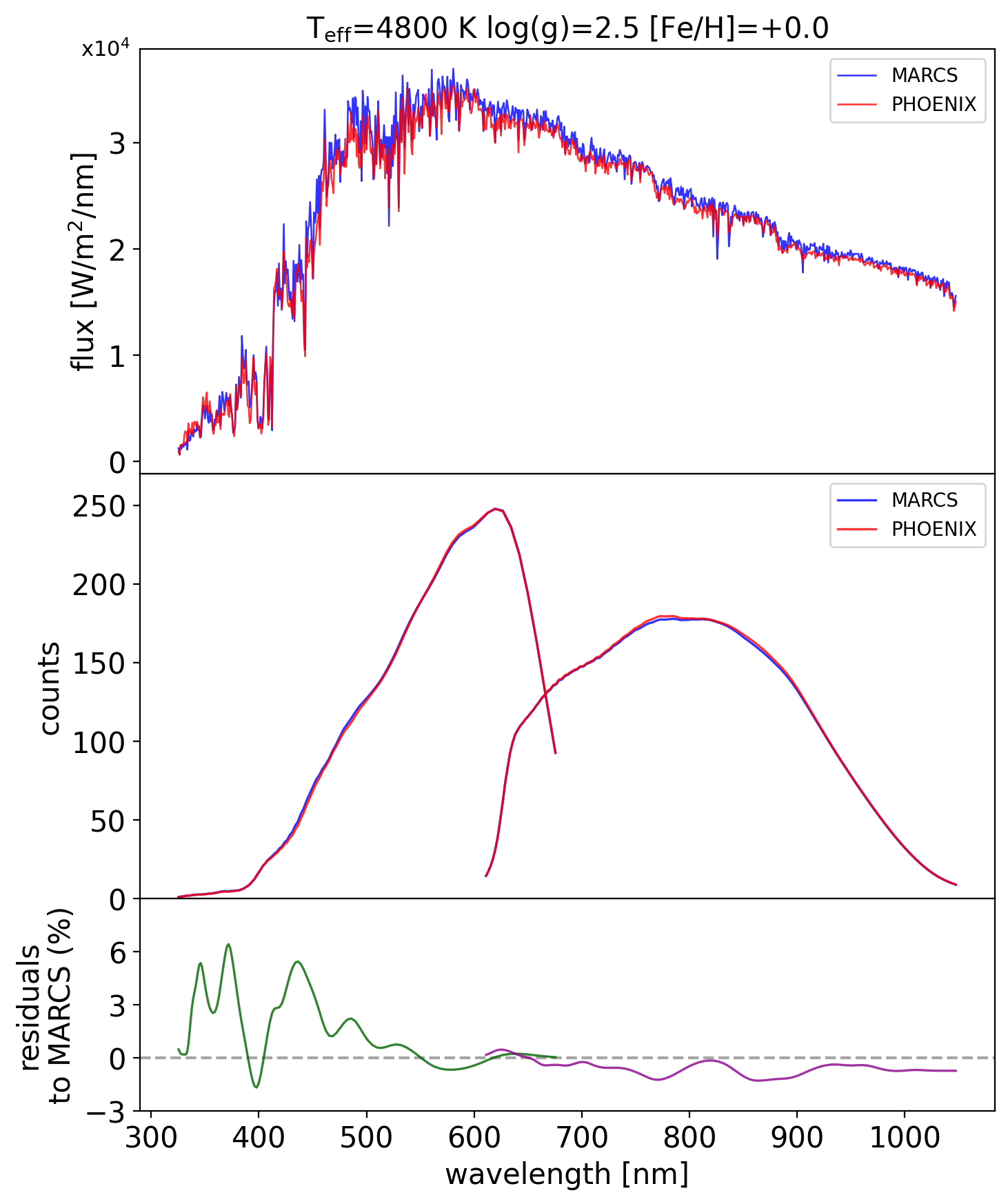}}
\caption{Same as Fig.\ref{fig::appendix_solar} for a Red Clump-like star, having \teff\,=\,4800 K, \logg\,=\,2.5 and solar metallicity, as modelled in the MARCS and \phx\ libraries. }\label{fig::appendix_RC}
\end{figure}

\begin{figure}[!htpb]
\centerline{\includegraphics[width=\columnwidth]{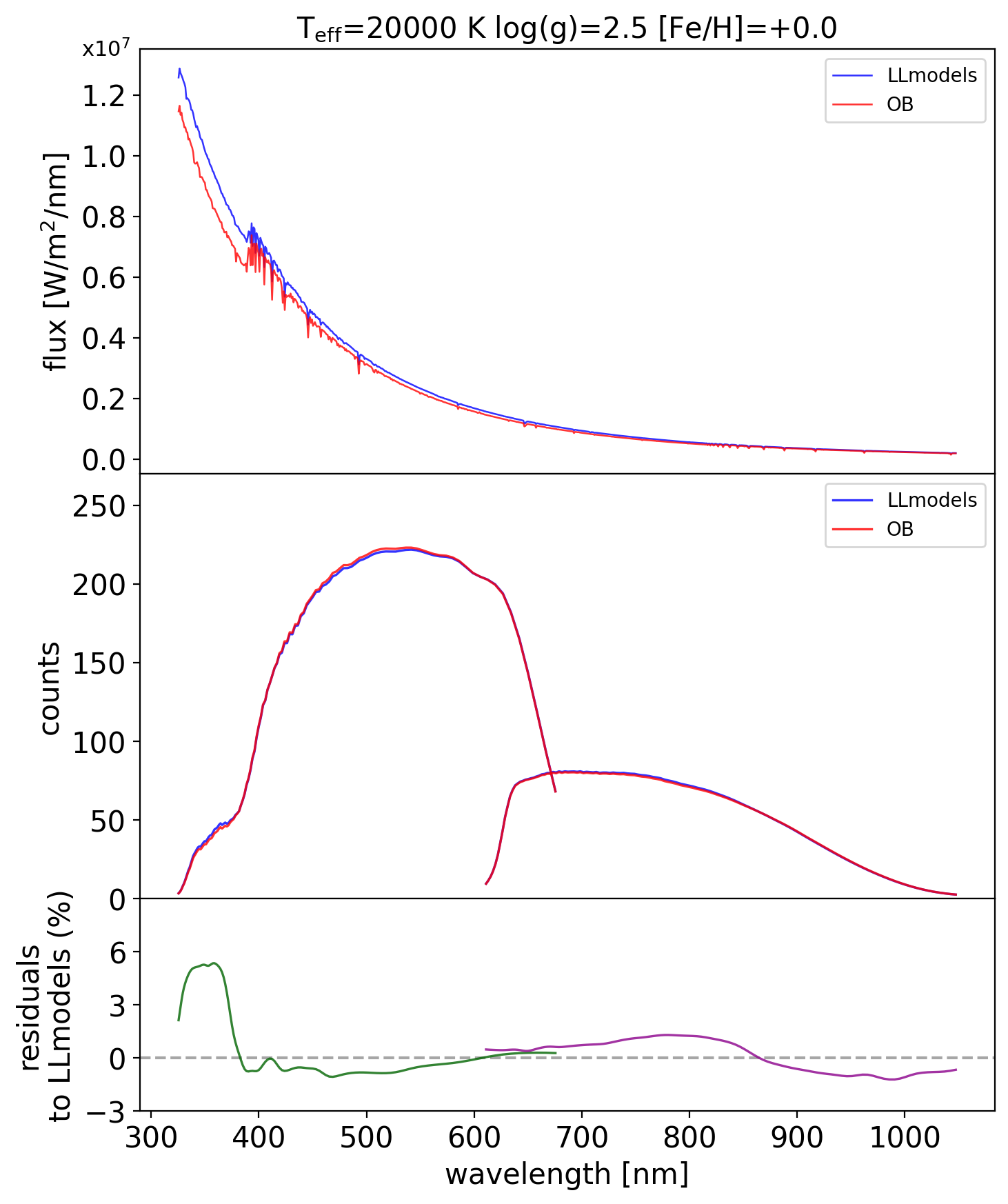}}
\caption{Same as Fig.\ref{fig::appendix_solar} for a hot B-type star, having \teff\,=\,20\,000 K, \logg\,=\,2.5 and solar metallicity, as modelled in the LLmodels and OB libraries  }\label{fig::appendix_B}
\end{figure}

\end{appendix}

\end{document}